\documentclass[11pt,a4paper]{article}
\usepackage[width=161mm,height=249mm,headheight=14pt]{geometry}
\usepackage{amsmath,amssymb,amsthm,microtype,enumitem,fancyhdr}
\usepackage{tikz}
\usepackage{hyperref}
\usepackage[capitalise,noabbrev,nameinlink]{cleveref}
\setlist[itemize]{label=$\bullet$,leftmargin=1.6em,topsep=4pt,itemsep=2pt,parsep=0pt}
\newtheorem{theorem}{Theorem}[section]
\newtheorem{lemma}[theorem]{Lemma}
\newtheorem{proposition}[theorem]{Proposition}
\newtheorem{corollary}[theorem]{Corollary}
\newtheorem{observation}[theorem]{Observation}
\theoremstyle{definition}
\newtheorem{definition}[theorem]{Definition}
\makeatletter
\renewcommand\paragraph{\@startsection{paragraph}{4}{\z@}{1.45ex plus .3ex minus .2ex}{-.65em}{\normalfont\normalsize\bfseries}}
\makeatother
\usetikzlibrary{arrows.meta,positioning}
\definecolor{ink}{HTML}{183451}
\definecolor{sea}{HTML}{00766F}
\definecolor{rust}{HTML}{A53C14}
\definecolor{slate}{HTML}{4B6076}
\definecolor{ice}{HTML}{E7F0F9}
\definecolor{mint}{HTML}{D9F2EC}
\definecolor{sand}{HTML}{FBE9D8}
\tikzset{
 proofpic/.style={font=\small\sffamily,draw=ink,text=ink,line width=.65pt,
   line cap=round,line join=round,>=Latex,inner sep=2pt},
 tag/.style={font=\footnotesize\sffamily\bfseries,text=slate},
 card/.style={draw=ink,rounded corners=2pt,minimum height=7mm,fill=ice},
 arr/.style={->,draw=ink,line width=.9pt},
 hot/.style={draw=rust,fill=sand,line width=1pt},
 cool/.style={draw=sea,fill=mint,line width=1pt},
 dot/.style={circle,fill=ink,inner sep=1.8pt},
}

\newcommand{\FO}{\mathrm{FO}^2}
\newcommand{\Id}{\mathrm{Id}}

\hypersetup{colorlinks=true,linkcolor=ink,citecolor=sea,urlcolor=sea,
 pdftitle={Satisfiability in Two-Variable Logic with Transitivity and Transitive Closure},pdfauthor={Jakub Michaliszyn}}
\title{\LARGE\bfseries Satisfiability in Two-Variable Logic with\\ Transitivity and Transitive Closure}
\author{Jakub Michaliszyn\\[3pt]\small University of Wroc{\l}aw, Poland}
\date{}

\newenvironment{conditions}[1]{%
  \begin{list}{}{%
    \settowidth{\labelwidth}{#1}%
    \setlength{\labelsep}{.55em}%
    \setlength{\leftmargin}{\dimexpr\labelwidth+\labelsep+.15em\relax}%
    \setlength{\itemsep}{1pt}\setlength{\parsep}{0pt}%
    \setlength{\topsep}{3pt}%
    }%
}{\end{list}}

\begin{document}

\maketitle

\begin{abstract}
We prove that satisfiability in two-variable first-order logic with one transitive relation is decidable in \mbox{2-EXPSPACE}. We encode a partial order of cliques by a labelled linear order. The labels specify which comparisons are required and which are permitted. We show how to add comparisons one at a time while preserving incomparable witnesses, and use temporal logic over the reals to decide whether such an encoding exists. Satisfiability becomes undecidable when formulas can refer to both a binary relation and its reflexive transitive closure. This answers a question of Kieroński and Michaliszyn.
\end{abstract}

\section{Introduction}\label{sec:intro}

Two-variable first-order logic $\FO$ has a decidable satisfiability problem~\cite{GradelKV97}. With only two variable names one cannot express transitivity. We study two logics with transitivity built into their semantics. In $\FO[\mathrm{Trans}]$ a distinguished binary predicate $T$ must be transitive. In $\FO[E,E^*]$ formulas can refer both to an edge relation $E$ and to reachability along finite directed walks, including walks of length zero.

\begin{theorem}\label{thm:trans}
Satisfiability for $\FO[\mathrm{Trans}]$ is decidable in 2-EXPSPACE.
\end{theorem}

\begin{theorem}\label{thm:reach}
Satisfiability for $\FO[E,E^*]$ is undecidable even when the only additional predicates are unary.
\end{theorem}

We consider nonempty relational structures, finite or infinite, without constants or function symbols. Formulas use only $x,y$, which may be rebound. Equality is available unless explicitly excluded. Our undecidability reduction is a polynomial-time many-one reduction.

\paragraph{Earlier work.}
Pratt-Hartmann~\cite{PrattHartmann18} placed finite satisfiability for $\FO[\mathrm{Trans}]$ in 3-NEXPTIME. The decidability of satisfiability was listed as open in the survey of Kiero\'nski, Pratt-Hartmann and Tendera~\cite{KieronskiPT18} and by Pratt-Hartmann and Tendera~\cite{PrattHartmannT19}. Some satisfiable sentences have only infinite models. For instance, $\forall x\,\neg T(x,x)\land\forall x\exists y\,T(x,y)$ forces an infinite ascending chain. Szwast and Tendera~\cite{SzwastT19} proved decidability when existential quantifiers are guarded by transitive atoms and explained the gap in their earlier argument for the full logic~\cite{SzwastT13}. Marzec and Tendera~\cite{MarzecT26} studied incomparable witnesses over partial orders and obtained decidability for mixed witnesses when all other predicates are unary and the universal conjuncts satisfy additional restrictions.

Kieroński and Michaliszyn~\cite{KieronskiM12} proved decidability for a universal fragment with transitive closure and asked whether it extends to the full two-variable logic. \Cref{thm:reach} answers their Open Question~1. The reduction also applies to their semantics with equality and nonempty walks. We replace $E^*(x,y)$ by $x=y\lor E^+(x,y)$, where $E^+$ is reachability along nonempty walks.

\paragraph{Proof outline.}
For \cref{thm:trans} we replace each clique by a coloured point (\cref{sec:po}). The resulting partial order may be infinite. We encode it by a linear extension with a bounded number of labels (\cref{sec:tests,sec:forward}). Two points that occur in a fixed order on the line may still be incomparable in the partial order.

To reconstruct a partial order from the line, we choose witnesses one at a time (\cref{sec:reconstruct}). A single choice can affect infinitely many points. Placing $x$ below $b$ puts every predecessor of $x$ below every successor of $b$. A point above $b$ might thereby lose its only incomparable witness. We show that protecting one representative of each relevant class at each step suffices to prevent such a loss. We then check the conditions on the line in temporal logic over the reals (\cref{sec:check}).

For \cref{thm:reach} we encode a tiling of the plane (\cref{sec:grid}). On each axis, the absence of paths through two chains identifies three consecutive positions. Their overlap lets us recover the grid even when the chains are dense.

\section{Reduction to the order problem}\label{sec:po}

The transitive relation $T$ induces a partial order on cliques. We reduce satisfiability to the \emph{order problem} of Definition~\ref{def:order} by recording, for each clique, which witnesses it needs in other cliques. Two requests may prescribe incompatible facts on the same pair of elements. We use separate copies of the target clique whenever possible and fix the contacts of all remaining cliques in advance.

\subsection{Normal form, cliques and 1-types}\label{sec:colours}

Let $n$ be the length of the input sentence. As usual for two-variable logic~\cite{GradelKV97}, we first bring it into \emph{Scott normal form}
\[
 \Psi=\forall x\forall y\,\theta(x,y)\ \land\
       \bigwedge_{\nu=1}^k\forall x\exists y\,\eta_\nu(x,y),
\]
with quantifier-free $\theta$ and $\eta_\nu$, $k\ge1$, and only unary and binary predicates. The sentence $\Psi$ has polynomial size. Every model of the input yields a model of $\Psi$, and every model of $\Psi$ yields a model of the input on the same domain with the same interpretation of $T$. This also holds for singleton domains. We give the construction below.

\emph{Arity.} Let $G$ be a predicate of arity $r\ge3$. The \emph{pattern} of an atom of $G$ is the sequence of variables in its argument places. For the two constant patterns we use a fresh unary predicate $G_c$, writing $G_c(x)$ for $G(x,\ldots,x)$. We group the remaining patterns occurring in the input into classes up to swapping $x$ and $y$. For each class we choose a representative $\pi$. We use a fresh binary predicate $G_\pi$, writing $G_\pi(x,y)$ for the atom with pattern $\pi$ and $G_\pi(y,x)$ for the atom with the swapped pattern. At most $n$ patterns occur, so we add polynomially many predicates. For example, $G(x,y,x)$ and $G(y,x,y)$ become $G_\pi(x,y)$ and $G_\pi(y,x)$. When $x=y$, all patterns describe the same tuple, so we add $\forall x\,(G_\pi(x,x)\leftrightarrow G_c(x))$. For a fixed predicate and two distinct elements, the tuple determines which argument places contain each element. Swapping the two elements and the pattern together gives the same entry of $G_\pi$. Hence every interpretation of the new predicates satisfying these conditions comes from an interpretation of $G$, which is arbitrary on tuples whose patterns do not occur.

\emph{Quantifiers.} We rewrite universal quantifiers using negation and existential quantification. Each occurrence of a quantified subformula gets a fresh predicate for its truth value, unary if the occurrence has a free variable and nullary otherwise. For an occurrence $\exists y\,\chi$, let $\chi^\circ$ be obtained by replacing the maximal quantified subformula occurrences in $\chi$ by their new atoms. Up to renaming variables, the occurrence is defined by the two conjuncts
\[
 \forall x\forall y\,(\chi^\circ\to U),\qquad
 \forall x\exists y\,(\neg U\lor\chi^\circ),
\]
where $U$ is its new atom, either $U(x)$ or nullary. Replacing the maximal quantified occurrences of the input in the same way gives a quantifier-free sentence $\xi$. We add $\forall x\exists y\,\xi$, which is equivalent to $\xi$ on nonempty domains. Finally, we replace each nullary symbol $U$, including any from the input, by a fresh unary $\hat U(x)$ and add $\forall x\forall y\,(\hat U(x)\leftrightarrow\hat U(y))$. Grouping the universal conjuncts gives $\Psi$.

\emph{Correctness.} Given a model of the input, we interpret each new predicate by the truth of its occurrence. Conversely, in a model of $\Psi$ the two defining conjuncts say that $U$ holds exactly when $\exists y\,\chi^\circ$ holds. By induction on the quantifier depth, each new predicate holds exactly where its occurrence is true. Then the conjunct for $\xi$ gives the input.

\paragraph{Cliques.}
A \emph{clique} is an equivalence class of
\(
 x=y\ \lor\ \bigl(T(x,y)\land T(y,x)\bigr).
\)
Transitivity makes $T$ complete inside each clique, except for a possible missing loop in a singleton clique. It also makes the \emph{status} of two distinct cliques uniform. We write $X<Y$ if $T$ goes from $X$ to $Y$, $X>Y$ for the reverse, and $X\perp Y$ if neither direction holds. This defines a strict partial order on cliques. Thus a point of the order problem will stand for a whole clique. An element can find a witness either inside its own clique or in a clique of one of the three statuses just described.

\paragraph{1-types and entries.}
A \emph{1-type} of an element $a$ tells us which facts $U(a)$ and $B(a,a)$ hold, for every unary predicate $U$ and binary predicate $B$. There are $q\le 2^{n^{O(1)}}$ 1-types. For two distinct elements, an \emph{entry} gives all binary facts in both directions except $T$, which is fixed by the cliques. An entry is \emph{legal} if $\theta$ holds in both directions. Given the 1-types and the two $T$-facts, legality and the truth of each $\eta_\nu$ depend only on the entry. Different unordered pairs can be filled independently.

For example, suppose that a conjunct asks for a witness $y$ with $T(x,y)\land\neg T(y,x)\land U(y)\land B(x,y)$. The order tells us to look strictly above the clique of $x$. The 1-type of $y$ tells us whether $U(y)$ holds. It remains to choose a legal entry for the pair $x,y$ that contains $B(x,y)$.

\subsection{Bounding the cliques}\label{sec:small}

\begin{lemma}\label{lem:small}
If $\Psi$ has a model, then it has one in which every clique has at most $\ell=2^{n^{O(1)}}$ elements.
\end{lemma}

\begin{proof}
The bound holds for a one-element model. For larger domains we use two lemmas proved in Pratt-Hartmann's paper, numbered as in the arXiv version~\cite{PrattHartmann17} of~\cite{PrattHartmann18}. Both lemmas assume domains of size at least two, following the general convention of that paper. By \cite[Lemma~32]{PrattHartmann17}, there is a sentence $\Psi^*$ in the transitive normal form of~\cite{PrattHartmann17}, of polynomial size, that implies $\Psi$ and such that every model of $\Psi$ expands to a model of $\Psi^*$. Hence $\Psi^*$ is satisfiable. By \cite[Lemma~35]{PrattHartmann17}, it has a model in which every clique has size at most exponential in the size of the signature. Pratt-Hartmann credits Szwast and Tendera~\cite{SzwastT13} with this bound and reproduces their proof. In the unrestricted case, the proof of that lemma starts from a countable model, which exists by the downward L\"owenheim--Skolem theorem. The reduct of the new model is a model of $\Psi$. Cliques depend only on $T$, so the reduct has the same cliques.
\end{proof}

\subsection{The order problem}\label{sec:orderproblem}

We think of a model as a partial order of cliques. Each clique
has a \emph{colour} describing its internal structure and carries
a set of \emph{features} visible to other cliques. For example,
a feature may say that the clique contains an element of a given
1-type.

Let $C$ be a finite nonempty set of colours and $\mathcal F$
a finite set of features. Each colour $c$ carries a set
$\sigma(c)\subseteq\mathcal F$ of features.
In a coloured strict partial order we write $c(x)$ for the colour
of $x$ and $\sigma(x)=\sigma(c(x))$. For a feature $f$, a point carrying $f$ is
called an \emph{$f$-point}. We write $x\perp y$ if $x$ and $y$
are distinct and incomparable. A \emph{chain} is a set of
pairwise comparable points.

An \emph{alternative} $(s,f)$ asks for a point $y$ carrying feature $f$ such that $x\mathrel{s}y$, where $s\in\{<,>,\perp\}$. We call $y$ a \emph{witness}. A \emph{requirement} is a disjunction of alternatives. One witness for any of them suffices. An empty disjunction can never be satisfied.

\begin{definition}[Order problem]\label{def:order}
\emph{Input.} Sets $C,\mathcal F$ and a map $\sigma$ as above,
a finite list $\mathit{Req}(c)$ of requirements for each
$c\in C$, and two sets of forbidden pairs
$Z_<,Z_\perp\subseteq\mathcal F^2$, with $Z_\perp$ symmetric.

\emph{Question.} Is there a $C$-coloured strict partial order,
called a \emph{solution}, satisfying the following conditions?
\begin{conditions}{(S1)}
\item[(S1)] Every colour occurs.
\item[(S2)] If $x<y$, then
  $(\sigma(x)\times\sigma(y))\cap Z_<=\varnothing$.
\item[(S3)] If $x\perp y$, then
  $(\sigma(x)\times\sigma(y))\cap Z_\perp=\varnothing$.
\item[(S4)] Every point $x$ satisfies all requirements
  in $\mathit{Req}(c(x))$.
\end{conditions}
\end{definition}

Two colours $c,d$ \emph{conflict}, written $K(c,d)$, if
$(\sigma(c)\times\sigma(d))\cap Z_\perp\ne\varnothing$.
We write $K(x,y)$ for $K(c(x),c(y))$ and say that the points $x$ and $y$ conflict.
Thus (S3) says that distinct conflicting points must be comparable.

For example, if $(g,g)\in Z_\perp$, then the $g$-points of a solution form a chain. If moreover some colour carries $g$ and every colour carrying $g$ has the requirement $(<,g)$, then this chain is nonempty and has no greatest point, so every solution is infinite.

We can restrict attention to countable solutions. In any solution we fix a witness for each requirement at each point. We keep one point of each colour and all points reached from these by finitely many witness choices. The induced order satisfies (S1)--(S4).

\subsection{From sentences to order instances}\label{sec:skeletons}

By Lemma~\ref{lem:small} we may describe each clique completely. To describe how it interacts with the rest of the model, the first question is whether we can use several copies of it. For example, two elements might each ask the other to be a witness, one requiring a binary fact and the other forbidding that same fact. Separate copies let us meet these demands on different pairs. When copying is impossible, we have to settle both directions together.

\paragraph{Descriptions and contacts.}
A \emph{clique description} gives all facts inside a nonempty numbered clique of size at most $\ell$, namely the 1-types of its elements and the entries of its pairs. We require, as in every clique, that $\theta(x,y)$ holds for all its elements $x,y$, including $x=y$, and that each element satisfies $T(x,x)$ if there are at least two elements. When reading a model, we fix one numbering for each clique, and say that the clique \emph{realises} the resulting description. For two descriptions and a status, a \emph{contact table} gives an entry for each pair of elements across the two cliques. A table is legal if all its entries are legal. A status is \emph{legal} for two descriptions if there is a legal contact table for this status. Equivalently, every pair of 1-types across the two cliques admits a legal entry in this status.

\paragraph{Rigid descriptions.}
A description is \emph{rigid} if no status is legal between two copies of it. For instance, a description containing a $U$-element is rigid if $\theta$ allows at most one $U$-element. A rigid description can be realised by at most one clique. Moreover, there are few rigid cliques.

\begin{lemma}\label{lem:rigid}
In every model of $\Psi$, each rigid description is realised by at most one clique, and at most $q^4$ cliques have rigid descriptions.
\end{lemma}

\begin{proof}
Let $D$ be a rigid description. Since $<$ is not legal between two copies of $D$, there are 1-types $\alpha,\beta$ occurring in $D$ with no legal entry from an $\alpha$-element to a $\beta$-element in a strictly higher clique. Since $\perp$ is not legal either, there are 1-types $\gamma,\delta$ occurring in $D$ with no legal entry between a $\gamma$-element and a $\delta$-element in incomparable cliques. We map $D$ to the quadruple $(\alpha,\beta,\gamma,\delta)$. Let $X\ne Y$ be two cliques that both contain elements of all four 1-types of a quadruple. Then $X<Y$ is impossible, since $X$ contains an $\alpha$-element and $Y$ a $\beta$-element. For the same reason $Y<X$ is impossible, and the 1-types $\gamma,\delta$ exclude $X\perp Y$. So each quadruple is contained in at most one clique. A clique realising $D$ contains the quadruple of $D$. Hence $D$ is realised by at most one clique, and distinct cliques with rigid descriptions have distinct quadruples. There are at most $q^4$ quadruples.
\end{proof}

We can therefore record the contacts with rigid cliques as part of the description of each remaining clique. We fix a set $\mathcal D_{\mathrm{rig}}$ of rigid descriptions, those to be realised. A \emph{colour} for $\mathcal D_{\mathrm{rig}}$ is of one of two kinds.
\begin{itemize}
\item A \emph{rigid colour} is a description $D\in\mathcal D_{\mathrm{rig}}$.
\item A \emph{nonrigid colour} is a nonrigid description together with, for each $D\in\mathcal D_{\mathrm{rig}}$, a legal status and a legal contact table between the two. We call them the \emph{recorded} status and table towards $D$.
\end{itemize}
Two cliques with the same nonrigid description may have different colours. A \emph{skeleton} has
\begin{itemize}
\item a set $\mathcal D_{\mathrm{rig}}$ of at most $q^4$ rigid descriptions,
\item for any two distinct $D,D'\in\mathcal D_{\mathrm{rig}}$, a legal status and a legal contact table from $D$ to $D'$, such that the choice for $(D',D)$ is the reverse of the choice for $(D,D')$,
\item a nonempty set $C$ of colours for $\mathcal D_{\mathrm{rig}}$ with $\mathcal D_{\mathrm{rig}}\subseteq C$.
\end{itemize}
The algorithm tries all skeletons. Each skeleton $S$ will be discarded or yield an instance $I_S$ of the order problem.

\paragraph{The instance $I_S$.}
The instance uses the colours $C$ and the following features.
\begin{itemize}
\item $a_\alpha$ for each 1-type $\alpha$, indicating a nonrigid clique containing an element of 1-type $\alpha$,
\item $e_D$ for each $D\in\mathcal D_{\mathrm{rig}}$, meaning that the clique is the one realising $D$,
\item $e_{D,s}$ for each $D\in\mathcal D_{\mathrm{rig}}$ and status $s$, indicating a nonrigid clique with status $s$ towards the one realising $D$.
\end{itemize}
Accordingly, each rigid colour $D$ carries only $e_D$. A nonrigid colour carries $a_\alpha$ for every 1-type $\alpha$ in its description, and $e_{D,s}$ for its recorded status $s$ towards each $D\in\mathcal D_{\mathrm{rig}}$.

For features $f,g$, we forbid $<$ by putting $(f,g)$ in $Z_<$, we forbid $>$ by putting $(g,f)$ in $Z_<$, and we forbid $\perp$ by putting both pairs in $Z_\perp$. We apply these prohibitions as follows.
\begin{itemize}
\item Between $a_\alpha$ and $a_\beta$ we forbid each status with no legal entry for $\alpha,\beta$.
\item Between $e_{D,s}$ and $e_D$ we allow only $s$. Between $e_D$ and $e_{D'}$ for distinct rigid colours we allow only the status chosen in the skeleton.
\item Between two occurrences of $e_D$ we forbid all three statuses. Together with (S1), this makes each rigid colour occur exactly once.
\end{itemize}

For element $j$ of a colour and conjunct $\nu$, we first look for a witness for $\eta_\nu$ in a clique specified by the skeleton. We look inside the source clique and in cliques whose contacts with it are fixed in advance. For a nonrigid colour these are the rigid cliques, through the recorded tables. For a rigid colour $D$ they are the other rigid cliques, through the tables of the skeleton, and the cliques of every nonrigid colour in $C$, through the tables recorded towards $D$. By (S1) every colour occurs in a solution, so a witness found this way will always be available. If a rigid colour has a pair $(j,\nu)$ without such a witness, we discard $S$. For each remaining pair $(j,\nu)$ of a nonrigid colour, let $\alpha$ be the 1-type of element $j$. The colour gets the requirement $(j,\nu)$, which is the disjunction of all alternatives $(s,a_\beta)$ such that some legal entry from $\alpha$ to $\beta$ in status $s$ satisfies $\eta_\nu$.

\begin{lemma}\label{lem:instance}
$\Psi$ has a model if and only if some skeleton yields a solvable order instance.
\end{lemma}

\begin{proof}
($\Rightarrow$) We apply Lemma~\ref{lem:small} and fix one numbering of each clique. We take the cliques as points, ordered by their status. We let $\mathcal D_{\mathrm{rig}}$ consist of the realised rigid descriptions, so $|\mathcal D_{\mathrm{rig}}|\le q^4$ by Lemma~\ref{lem:rigid}. We read off the colours, the statuses and the tables from the model, and let $C$ be the set of colours of all cliques. All entries are legal, so no pair $(a_\alpha,a_\beta)$ occurs in a prohibited status. By Lemma~\ref{lem:rigid}, each $D\in\mathcal D_{\mathrm{rig}}$ is realised by exactly one clique, so the prohibitions on $e_D$ and $e_{D,s}$ are respected as well, and each rigid colour occurs once. Every witness of the model lies inside the same clique, in a clique whose contact is fixed by the skeleton, or in another nonrigid clique. So the skeleton is not discarded, and for each requirement the original witness supplies an alternative.

($\Leftarrow$) Take a countable solution, as justified in \cref{sec:orderproblem}. Keep one clique for each rigid point and take countably many copies $A_0,A_1,\ldots$ of each nonrigid point $A$, including those with no outstanding requirements. Copies of distinct points inherit their status. Make the copies of one point pairwise incomparable if that status is legal. Otherwise order them by their indices. This is legal since $A$ is nonrigid and reversing the two copies exchanges $<$ and $>$. Replacing each point by a chain or an antichain in this way preserves the strict partial order. Interpret $T$ accordingly and install the internal descriptions and all tables involving rigid cliques.

Enumerate the outstanding triples consisting of a source copy $A_i$, an element $j$ in it and a conjunct $\nu$. For each triple, the solution supplies a witness $B$ for some alternative $(s,a_\beta)$. Thus $B$ is nonrigid and distinct from $A$. Choose a copy $B_t$ for which the unordered pair $\{A_i,B_t\}$ has never been used. Only finitely many pairs have been used so far, so such a copy exists. Give element $j$ and an element of 1-type $\beta$ in $B_t$ a legal entry satisfying $\eta_\nu$ in the requested direction. The choice of a fresh pair prevents inconsistent assignments even if the two points make requests of each other.

Fill every remaining pair independently with a legal entry. Such entries exist by the choice of status within each family of copies and by (S2) and (S3) between different nonrigid points. All prescribed witnesses survive, so the resulting structure satisfies $\Psi$.
\end{proof}

\paragraph{Size of the instance.}
We put $p=n+q+\ell+k+2$. There are at most $q+4q^4$ features, so their number is polynomial in $p$. Each colour, including its tables and its at most $\ell k$ requirements, takes $p^{O(1)}$ bits, so there are at most $2^{p^{O(1)}}$ colours. We prove the following bound in Sections~\ref{sec:decide}--\ref{sec:check}.

\begin{proposition}\label{prop:order}
For an order instance $I$, let $m=|\mathcal F|$, $N=|C|2^{4m^2}$ and $B=N(N+1)^{2m}$. The order problem is decidable in space polynomial in $B$ and the bit length of $I$.
\end{proposition}

\paragraph{Proof of \cref{thm:trans}.}
By the normal form and Lemma~\ref{lem:instance}, the input is satisfiable exactly when the order problem has a positive answer on $I_S$ for some skeleton $S$. A skeleton takes $2^{p^{O(1)}}$ bits, including one bit per possible colour for membership in $C$, so all skeletons can be enumerated in space $2^{p^{O(1)}}$. For every resulting instance, $m\le p^{O(1)}$ and $|C|\le 2^{p^{O(1)}}$, so both $B$ and the bit length of $I_S$ are at most $2^{p^{O(1)}}$. We run the procedure of Proposition~\ref{prop:order}. Since $p\le 2^{n^{O(1)}}$, the total space is $2^{2^{n^{O(1)}}}$.

\section{Solving the order problem}\label{sec:solve}

To prove Proposition~\ref{prop:order}, we characterise solvable instances by the existence of a \emph{certificate}. A certificate consists of a labelled linear order and two relations on its labels. We bound the number of labels independently of the size of the order.

\subsection{The certificate}\label{sec:tests}\label{sec:decide}
\paragraph{Labels.}
Let $\Lambda$ be a finite set of labels partitioned into \emph{classes}, each with a colour. Several classes may have the same colour. Write $c(\lambda)$ for the colour of the class of $\lambda$ and put $\sigma(\lambda)=\sigma(c(\lambda))$. Two labels conflict if their colours conflict. The classes of two labels determine whether their comparison is required. Labels within one class may differ in which further comparisons are permitted.

\paragraph{Required and permitted comparisons.}
We use a relation $R$ (required) on classes and a relation $P$ (permitted) on labels. We write $R(\lambda,\mu)$ for the induced relation on labels. Thus $R(\lambda,\mu)$ requires every point in the class of $\lambda$ to lie below every point in the class of $\mu$. A \emph{label system} consists of these data with $R\subseteq P$ and the following properties for all $\lambda,\mu,\nu\in\Lambda$.
\begin{conditions}{(L1)}
\item[(L1)] $P$ is transitive, and if $P(\lambda,\mu)$ holds, no pair in $\sigma(\lambda)\times\sigma(\mu)$ belongs to $Z_<$.
\item[(L2)] $P(\lambda,\mu)\land R(\mu,\nu)$ implies $R(\lambda,\nu)$, and $R(\lambda,\mu)\land P(\mu,\nu)$ implies $R(\lambda,\nu)$.
\end{conditions}
By (L1), composing permitted comparisons preserves permission. By (L2), if even one comparison in the composition is required, so is the result. In particular, since $R\subseteq P$, condition (L2) implies that $R$ is transitive.

\paragraph{Lines.}
A \emph{line} is a countable linear order $(Q,\prec)$ with a label at each position. We write $\preceq$ for the reflexive closure of $\prec$.

If $x\prec y$, we say that $x$ \emph{precedes} $y$ and $y$ \emph{follows} $x$. We keep the words \emph{below} and \emph{above} for partial orders. We speak of \emph{positions} of a line and of \emph{points} of a solution. Positions inherit colours, features and the relations $P,R,K$ from their labels. Thus $P(x,y)$ means that $P$ holds between the labels of $x$ and $y$.

\paragraph{Forced comparisons and bounds.}
A \emph{conflict path} is a sequence $x_0\prec\cdots\prec x_j$ with $j\ge1$ and $K(x_{i-1},x_i)$ for each step. A position $u$ is \emph{forced below} $z$ (and $z$ \emph{forced above} $u$) if $R(u,z)$ holds or a conflict path leads from $u$ to $z$.

Let $I(z)$ be the set of positions forced below $z$, together with $z$ itself if $K(z,z)$ holds. Let $O(z)$ be the set of positions forced above $z$, again together with $z$ if $K(z,z)$ holds. Thus $u\in I(z)$ if and only if $z\in O(u)$. For a set $A$ of positions, we call $z$ a \emph{forced upper bound} of $A$ if $A\subseteq I(z)$, and a \emph{forced lower bound} of $A$ if $A\subseteq O(z)$.

\paragraph{Classes on the line.}
Each class of labels that occurs on the line gives a \emph{class of positions}, consisting of all positions with labels in that class. We write $[x]$ for the class containing $x$. If $x$ is required to be below one member of a class, it is required to be below all its members. The same holds for being above.

\begin{definition}[Witness test]\label{def:test}
An alternative $(s,f)$ \emph{passes} at $x$ if some class $S$ carrying $f$ satisfies the corresponding condition below.
\begin{conditions}{$(\perp,f)$}
\item[$(<,f)$] Every forced upper bound $z$ of $\{y\in S:P(x,y)\}$ satisfies $R(x,z)$.
\item[$(>,f)$] Every forced lower bound $z$ of $\{y\in S:P(y,x)\}$ satisfies $R(z,x)$.
\item[$(\perp,f)$] Some member of $S$ lies outside $I(x)\cup O(x)$, every forced upper bound $z$ of $S$ satisfies $\neg P(z,x)$, and every forced lower bound $z$ of $S$ satisfies $\neg P(x,z)$.
\end{conditions}
\end{definition}

We call the members of $\{y\in S:P(x,y)\}$, $\{y\in S:P(y,x)\}$ and $S$ the \emph{candidates} in the first, second and third tests, respectively.

In the first test, placing any candidate above $x$ also places every forced upper bound $z$ of the candidates above $x$. We require $R(x,z)$ for two reasons. By (L2), required comparisons are preserved under composition with permitted comparisons. Moreover, $R(x,z)$ implies $R(x,z')$ for every $z'\in[z]$. Neither property holds in general for conflict paths. The second test is dual.

In the third test, $S\not\subseteq I(x)\cup O(x)$ leaves at least one candidate for an incomparable witness. This may be $x$ itself if $x$ does not conflict with itself, since a copy of $x$ can then serve as its witness. If $z$ is a forced upper bound of $S$, putting $z$ below $x$ would put every candidate below $x$. The test therefore requires that $P(z,x)$ fail. The same argument applies to forced lower bounds with the order reversed.

\begin{definition}[Certificate]\label{def:certificate}
A \emph{certificate} consists of a label system and a line with labels from this system, satisfying the following conditions for all positions $x,y$.
\begin{conditions}{(C1)}
\item[(C1)] Every colour occurs.
\item[(C2)] If $R(x,y)$, then $x\prec y$. If $x\prec y$ and $K(x,y)$, then $P(x,y)$.
\item[(C3)] Each requirement of the colour of $x$ has an alternative that passes at $x$.
\end{conditions}
\end{definition}
By (C2) every step of a conflict path is permitted. Hence every forced comparison follows the line and is permitted by (L1) and $R\subseteq P$. The relation \emph{forced below} is transitive. Indeed, conflict paths concatenate, and by (L2) any composition of permitted comparisons involving a required comparison is itself required. Condition (C3) leaves the choice of individual witnesses to \cref{sec:reconstruct}.

If an alternative passes at a position $x$ of a certificate, the chosen test has at least one candidate. For $(\perp,f)$ this is explicit. For $(<,f)$, the position $x$ would otherwise be a forced upper bound of the empty set, so the test would give $R(x,x)$, contrary to (C2). The case of $(>,f)$ is dual.

\paragraph{Example (forced bounds).}
Give two colours their own features $a,b$. Forbid both $<$ and $\perp$ between $a$-points, making the $a$-point unique. Require a $b$-point above it, while every $b$-point requires an incomparable $a$-point. Allow all other pairs of features. These requirements are inconsistent. Yet on the two-position line $x_a\prec x_b$ with $R=\varnothing$ and only $P(x_a,x_b)$, the upper test passes because $x_b$ has no forced upper bound and $x_a$ lies outside $I(x_b)\cup O(x_b)$. The full incomparable test rejects this line because $x_a$ is a forced upper bound of $\{x_a\}$ and $P(x_a,x_b)$ holds.

\begin{lemma}\label{lem:line}
Let $m$, $N$ and $B$ be as in Proposition~\ref{prop:order}.
\begin{conditions}{(a)}
\item[(a)] An instance with a solution has a certificate with at most $B$ labels.
\item[(b)] An instance with a certificate has a solution.
\end{conditions}
\end{lemma}

\subsection{Labelling a solution}\label{sec:forward}
We prove Lemma~\ref{lem:line}(a). Fix a countable solution $(Q,<)$, as in \cref{sec:orderproblem}. Write $\le$ for the reflexive closure of $<$. For the line choose a linear extension $\prec$ of $<$~\cite{Szpilrajn30}. By (S3), $x\prec y$ and $K(x,y)$ together imply $x<y$.

\paragraph{Labels.}
For $f,h\in\mathcal F$, let $Y_{fh}$ consist of the points carrying both features. We allow $f=h$. The \emph{record} $r(x)$ consists of the colour of $x$ and the truth values of the following four statements for each $Y=Y_{fh}$:
\[
 \exists y\in Y\ (x<y),\qquad \forall y\in Y\ (y\le x),\qquad
 \exists y\in Y\ (y<x),\qquad \forall y\in Y\ (x\le y).
\]
We use pairs of features because a witness requested for its feature $f$ may conflict with another point through a different feature $h$.

For each record $a$ occurring in the solution, put $Q_a=\{u:r(u)=a\}$. These sets will be the classes of positions. We say that $a$ carries the features of its colour.

\paragraph{Example (refining a record).}
Take four points $u_1<\cdots<u_4$ of distinct colours carrying just $f$, and two more points $x,x'$ of one colour carrying no features. The sole prohibition is $(f,f)\in Z_\perp$. Both extra points require an incomparable $f$-point. Place them as follows, keeping $x\perp x'$.
\[
 u_1<x<u_3,\quad x\perp u_2,\qquad
 u_2<x'<u_4,\quad x'\perp u_3 .
\]
Both $x$ and $x^\prime$ have an $f$-point above and below them, so they have the same record. If they shared a label, every $u_j$ would be permitted either below or above both of them, since it is comparable with at least one of them and we permit all actual comparisons. Each $\{u_j\}$ is a class, and $u_j$ is its own forced upper and lower bound by self-conflict. Thus every candidate class would have a forced bound forbidden by the incomparable test. To distinguish $x$ and $x'$ it suffices to remember which classes of the chain lie below them.

\paragraph{Refining the labels.}
With at most $N$ records, storing the set of all classes weakly below $z$ would give only the bound $2^N$ on the number of such sets. We obtain a smaller bound using initial segments of the line. For each feature $h$ let $J_h(z)$ be the largest initial segment of the $h$-points on the line consisting entirely of points weakly below $z$ in the solution. In other words, an $h$-point $u$ belongs to $J_h(z)$ if every $h$-point $w\preceq u$ satisfies $w\le z$. Put
\[
 D(z)=\{a: Q_a\subseteq J_h(z)\text{ for some feature }h\text{ of }a\}.
\]
Define $U(z)$ dually using final segments and points weakly above $z$. The label of $z$ is
$\lambda(z)=(r(z),D(z),U(z))$. In particular, $a\in D(z)$ implies $u\le z$ for every $u\in Q_a$, although the converse can fail. In the example $J_f(x)=\{u_1\}$ and $J_f(x^\prime)=\{u_1,u_2\}$, so the record of $u_2$ distinguishes the two labels through $D$. We take the labels that occur as $\Lambda$, partition them by their first component and give each class the colour of its record.

\paragraph{The two relations.}

Put $R(\lambda(x),\lambda(z))$ if some $Y_{fh}$ has a member above $x$ and all its members weakly below $z$, or has a member below $z$ and all its members weakly above $x$. Here \emph{weakly} allows equality. Whether this holds depends only on the records of $x$ and $z$, so $R$ is well defined on classes.

Put $P_0(\lambda,\mu)$ if some point labelled $\lambda$ lies below some point labelled $\mu$. Let $P=P_0^+$ be its transitive closure using paths of positive length.

\paragraph{Finite covers.}
We use the following observation both here and later on. A subset $W'$ of a linearly ordered set $W$ is \emph{cofinal} in $W$ if for each $w\in W$ there is some $w'\in W'$ with $w\preceq w'$. An \emph{initial segment} contains every point preceding one of its members. A \emph{final segment} is defined dually.

\begin{observation}\label{obs:covers}
Let a finite family of subsets cover a nonempty linearly ordered set $W$.
\begin{conditions}{(a)}
\item[(a)] Some member of the family is cofinal in $W$.
\item[(b)] If all members are initial segments, one equals $W$. The same holds for final segments.
\item[(c)] If each member is an initial or a final segment, at most one of each kind suffices to cover $W$.
\end{conditions}
\end{observation}
\begin{proof}
For (a), suppose otherwise. For each member choose a point of $W$ strictly after all its elements. The last of the chosen points lies in no member of the cover. For (b), a cofinal initial segment contains every point of $W$. Reverse the order for final segments. For (c), apply (b) to the union of the initial segments with its induced order, and dually to the union of the final segments, omitting either union if empty.
\end{proof}

\begin{proof}[Proof of Lemma~\ref{lem:line}(a)]

\emph{Number of labels.}
There are at most $|C|2^{4m^2}=N$ records. For fixed $h$, the initial segments $J_h(x)$ are nested as $x$ varies. Since every point of $Q_a$ carries every feature of $a$, the sets
\[
 \{a:h\text{ is a feature of }a\text{ and }Q_a\subseteq J_h(x)\}
\]
are nested too. There are at most $N+1$ such sets, since each strict increase adds a record. Their union over $h$ is $D(x)$. Thus $D(x)$ takes at most $(N+1)^m$ values, and the same holds for $U(x)$ by reversal. This gives the bound $B=N(N+1)^{2m}$.

\emph{The label system.}
If $R(x,z)$ holds, then $x<z$, so $R\subseteq P_0\subseteq P$. Moving $x$ down or $z$ up preserves the two facts about $Y_{fh}$ witnessing $R(x,z)$. Since $R$ depends only on the records, this proves (L2) for an edge of $P_0$ in either argument and hence for a path.

Let $H(x)=\bigcup_{x<y}\sigma(y)$. The record determines $H(x)$ by the first statement for each $Y_{ff}$, while $D(x)$ and $U(x)$ are components of the label. All three sets thus depend only on $\lambda(x)$, and we write $D(\lambda)$, $U(\lambda)$ and $H(\lambda)$ for their common values at the points labelled $\lambda$. Along an edge $P_0(\lambda,\mu)$ we have
\[
 D(\lambda)\subseteq D(\mu),\qquad U(\mu)\subseteq U(\lambda),\qquad
 \sigma(\mu)\cup H(\mu)\subseteq H(\lambda).
\]
Indeed, if $x<y$, $J_h(x)\subseteq J_h(y)$ for each $h$, and the reverse inclusion holds for the dual final segments. Also $y$ and all points above it lie above $x$. Since these sets depend only on labels, the inclusions persist along paths, even if consecutive edges use different representatives. By (S2), $\sigma(\lambda)\times H(\lambda)$ avoids $Z_<$, giving (L1).

\emph{The certificate.}
Condition (C1) is (S1). Every comparison of the solution is permitted, and $R$ holds only for actual comparisons. Since conflicts are oriented by the linear extension, this proves (C2). In particular $u\in I(z)$ implies $u\le z$.

\emph{A common feature.} Let $A$ be a nonempty subset of one class with $A\subseteq I(z)$ and $\neg R(u,z)$ for every $u\in A$. There is a feature $h$ of this class such that
\begin{equation}\label{eq:cut}
 \text{every $h$-point $w$ satisfies}\qquad
 w\le z\quad\text{or}\quad (\forall u\in A)\ u<w .
\end{equation}
In particular $A\subseteq J_h(z)$, since the second case is impossible for $w\preceq u$ with $u\in A$.

Indeed, for each $u\in A$ take the second point $v_u$ of a conflict path from $u$ to $z$, or $v_u=z$ if $u=z$ and $K(z,z)$. Thus $u\le v_u\le z$. Choose a feature $h_u$ of $u$ responsible for the conflict, so that $v_u$ conflicts with every $h_u$-point. By Observation~\ref{obs:covers}(a), some feature $h$ is chosen cofinally in $A$. Suppose $w$ carries $h$ and $w\not\le z$. For arbitrary $u\in A$, take $u'\in A$ with $u\preceq u'$ and $h_{u'}=h$. Both $u$ and $w$ conflict with $v_{u'}$. As $u\preceq u'\preceq v_{u'}$, comparability gives $u\le v_{u'}$. Also $v_{u'}<w$, since $w\le v_{u'}$ would imply $w\le z$. This proves \eqref{eq:cut}.

For (C3) we show that every alternative with a witness in the solution passes. The test may succeed with a different class from that of the original witness.

\emph{Witnesses above.} For a class $S$ let $A_S=\{y\in S:P(x,y)\}$ be its set of candidates. Let $W$ be the nonempty set of all $f$-points $y>x$. We order $W$ by $\prec$, the order of the line. The intersections of $W$ with the classes form a finite cover of $W$. By Observation~\ref{obs:covers}(a), choose a class $S$ such that $W\cap S$ is cofinal in $W$. Every member of $W\cap S$ belongs to $A_S$, since all comparisons of the solution are permitted.

Suppose $A_S\subseteq I(z)$ and $\neg R(x,z)$. By (L2), $R(y,z)$ fails for every $y\in A_S$. Apply \eqref{eq:cut} to $A=W\cap S$, obtaining $h$. If some $w\in Y_{fh}$ satisfied $w\not\le z$, it would lie strictly above every point of $W\cap S$, hence above $x$ and in $W$. This contradicts cofinality. Thus all of $Y_{fh}$ lies weakly below $z$, and $W\cap S$ supplies a member above $x$. This gives $R(x,z)$, a contradiction. The lower test is dual.

\emph{Incomparable witnesses.} Take an $f$-point $w\perp x$ and let $a=r(w)$. Then $w\notin I(x)\cup O(x)$. Suppose $Q_a\subseteq I(z)$ and $P(z,x)$. If $R(w,z)$, then (L2) gives $R(w,x)$, which is impossible. Otherwise no member of $Q_a$ is required to be below $z$. By \eqref{eq:cut}, $Q_a\subseteq J_h(z)$ for some feature $h$ of $a$. Thus $a\in D(z)\subseteq D(x)$, giving $w\le x$, again impossible. The argument for forced lower bounds is dual.
\end{proof}

\subsection{From a certificate to a solution}\label{sec:reconstruct}
We prove Lemma~\ref{lem:line}(b). Starting from the forced comparisons, we add witnesses one at a time. The difficulty is to preserve incomparable witnesses when adding a comparison has consequences at infinitely many positions.

\paragraph{Twins and the initial order.}
Fix a certificate. Replace each position that does not conflict with itself by a consecutive sequence of copies indexed by the natural numbers, all with the original label. Call copies of the same position \emph{twins}. Leave every other position unchanged. Twins will be incomparable in the initial order, so they can serve as incomparable witnesses for one another. Write $(Q,\prec)$ for the resulting line and use $I,O$ for the sets defined on this line.

This line is again a certificate. Twins are consecutive and do not conflict, so a conflict path contains at most one copy of each original position. Therefore whether $u\in I(z)$ holds depends only on the original positions of $u$ and $z$. The sets $I(z)$, $O(z)$ and the candidate sets thus arise from the original ones by replacing each member by all its copies, and the witness tests still pass. No required comparison or conflict occurs between twins, so (C1) and (C2) hold as well.

Define the \emph{initial order} by
\[
 x<_0 y \quad\Longleftrightarrow\quad x\text{ is forced below }y.
\]

\paragraph{Choosing alternatives.}
For each requirement at each position $x$ of the line with twins, fix an alternative that passes at $x$ and a class witnessing the test. We call the requirement \emph{upper}, \emph{lower} or \emph{incomparable} according as the chosen alternative is $(<,f)$, $(>,f)$ or $(\perp,f)$. Its candidates are those of the chosen test in the fixed class. In this construction a witness must be one of these candidates and must lie strictly above $x$, strictly below $x$ or be incomparable with $x$, respectively.

\paragraph{Cones.}
For a strict partial order $<$ on $Q$, the \emph{lower cone} of $z$ is ${\downarrow}z=\{u:u\le z\}$ and the \emph{upper cone} is ${\uparrow}z=\{u:z\le u\}$.

\paragraph{Processing the requirements.}
Enumerate the requirements at all positions of $Q$. Start with the initial order $<_0$ and $F_0=\varnothing$. At stage $n$ write $<$ for $<_n$ and $F$ for $F_n$. Let the next requirement be at $x$. Once a position enters $F$, it stays there. We preserve the order on $F$ so that each incomparable witness we have chosen remains incomparable with the position it serves.

\emph{Incomparable requirement.} Choose a current witness $b$. Leave the order unchanged and put $F_{n+1}=F\cup\{x,b\}$.

\emph{Upper requirement.} Let $A$ be its candidate set. For every class $S$ with $S\not\subseteq{\downarrow}x$ choose one $w_S\in S\setminus{\downarrow}x$. Let $G$ consist of $x$, the points of $F$ and these finitely many representatives. Choose $b\in A$ satisfying
\begin{equation}\label{eq:guard}
 b\le z\quad\Longrightarrow\quad R(x,z)\qquad(z\in G).
\end{equation}
If $b\le z$ for some $z\in G$, then $x$ is already below $z$, so adding $x<b$ cannot enlarge the lower cone of $z$. Including $x$ in $G$ rules out $b\le x$ and hence a cycle. Including $F$ protects the witnesses already chosen. The representatives $w_S$ will ensure that every incomparable requirement still has a witness, even if we have yet to choose one.

Put
\[
 {<_{n+1}}={<'}={<}\cup(\downarrow x\times\uparrow b),
 \qquad F_{n+1}=F.
\]
Both cones refer to $<_n$. The representatives in $G$ are used only at this stage. The line $\prec$ stays fixed. It need not extend the new order, since $b$ may precede $x$ on the line.

\emph{Lower requirement.} Reverse the order and the direction of $R$ in the choice above. Thus we take representatives outside $\uparrow x$, require $z\le b\Rightarrow R(z,x)$ for $z\in G$, and add $\downarrow b\times\uparrow x$ to the order. Again $F_{n+1}=F$.

We define the relation $<_\infty$ on $Q$ as follows.
If the enumeration ends, let $<_\infty$ be the last order. Otherwise, we define $<_\infty$ as $\bigcup_{n\ge0}{<_n}$.

This concludes the construction. The remainder of this section is devoted to its correctness. 

\paragraph{Finite stages.}
By (C2) and the remarks after Definition~\ref{def:certificate}, $<_0$ is a strict partial order with $R\subseteq{<_0}\subseteq P$. Initially each incomparable requirement at $x$ has a witness. Indeed, the test gives a candidate $s$ outside $I(x)\cup O(x)$. If $s\ne x$, use $s$. If $s=x$, then $x$ does not conflict with itself and any other twin of $x$ works. We shall preserve this property at every finite stage.

At each finite stage we have $ {<_0}\subseteq{<}\subseteq P$ and the following property.
\begin{equation}\label{eq:cones}
\begin{gathered}
\text{Each lower cone is a finite union of lower cones of $<_0$,}\\
\text{and each upper cone is a finite union of upper cones of $<_0$.}
\end{gathered}
\end{equation}
This holds initially, when the cones of $z$ are $I(z)\cup\{z\}$ and $O(z)\cup\{z\}$. To preserve \eqref{eq:cones} it will suffice to show that each new cone is the union of at most two old cones of the same kind.

\paragraph{Initial and final segments.}
For each class $S$ and position $z$, the set $I(z)\cap S$ is an initial segment of $S$ in the order $\prec$. Indeed, let $u,v\in S$ with $u\prec v$ and $v\in I(z)$. If $R(v,z)$, then $R(u,z)$ since $R$ is defined on classes. If a conflict path leads from $v$ to $z$, replace its first position by $u$, which has the same colour and precedes $v$. Finally, if $v=z$ and $K(z,z)$, then $u\prec z$ and $K(u,z)$, giving a path of one step. In each case $u\in I(z)$. Dually, $O(z)\cap S$ is a final segment of $S$.

\paragraph{Covering the candidates.}
The witness tests refer to $I(z)$ and $O(z)$ on the fixed line. The following lemma translates them into statements about cones in the current order.

\begin{lemma}\label{lem:cover}
Let $<$ be any strict partial order with $ {<_0}\subseteq{<}\subseteq P$ satisfying \eqref{eq:cones}. Let $A$ be the set of candidates of a requirement at $x$.
\begin{conditions}{(a)}
\item[(a)] If finitely many cones cover $A$, then at most one lower and at most one upper cone among them already cover $A$.
\item[(b)] If finitely many lower cones cover $A$, one of them contains a forced upper bound of $A$.
\item[(c)] If the requirement is upper, then $A$ is not covered by finitely many cones ${\downarrow}z$ with $\neg R(x,z)$.
\item[(d)] If the requirement is incomparable, then neither ${\downarrow}x$ nor ${\uparrow}x$ contains $A$.
\end{conditions}
The duals of (b) and (c) for upper cones and lower requirements hold as well.
\end{lemma}
\begin{proof}
The set $A$ is nonempty by the remark after Definition~\ref{def:certificate}. Let finitely many cones cover $A$. By \eqref{eq:cones}, each lower cone ${\downarrow}z$ among them is a union of finitely many sets $I(p)\cup\{p\}$ with $p\le z$, and each upper cone ${\uparrow}z$ is a union of finitely many sets $O(q)\cup\{q\}$ with $z\le q$. We claim that the sets $I(p)$ and $O(q)$ without the added points $p,q$ still cover $A$. Let $y\in A$. If $y$ conflicts with itself, then $y\in I(y)\cap O(y)$, so nothing is lost if $y$ is one of the added points. Otherwise $y$ has infinitely many twins, all of them in $A$. One of them is not an added point, so it lies in some $I(p)$ or $O(q)$, and this set contains $y$ as well.

Since $A$ lies in one class, the sets $I(p)\cap A$ are initial segments of $A$ and the sets $O(q)\cap A$ are final segments. By Observation~\ref{obs:covers}(c) at most one of each kind suffices, and we keep the cones from which they come. This proves (a). If all the cones are lower, then $A\subseteq I(p)$ for one of the $p$ by Observation~\ref{obs:covers}(b). So $p$ is a forced upper bound of $A$, and $p\le z$ for one of the given cones ${\downarrow}z$. This proves (b).

For (c), suppose that such cones cover $A$. Then (b) gives one of these $z$ and a forced upper bound $p\le z$ of $A$. The test gives $R(x,p)$, so $R(x,z)$ holds by equality if $p=z$ and by (L2) otherwise, a contradiction. For (d), suppose that $A\subseteq{\downarrow}x$. Then (b) gives a forced upper bound $p\le x$ of $A$. Either $p=x$ or $P(p,x)$, and the test excludes both. In the first case $A\subseteq I(x)$ contradicts the required candidate outside $I(x)\cup O(x)$. The case of ${\uparrow}x$ is dual.
\end{proof}

\begin{lemma}[Extension by one comparison]\label{lem:extension}
Suppose the current order satisfies the hypotheses of Lemma~\ref{lem:cover}, every incomparable requirement has a witness and $F$ is finite. For any choice of representatives in the upper step, some candidate satisfies \eqref{eq:guard}. Every such choice gives a new order satisfying the same hypotheses, agreeing with the old order on $F$ and preserving the existence of a witness for every incomparable requirement. The lower step is dual.
\end{lemma}

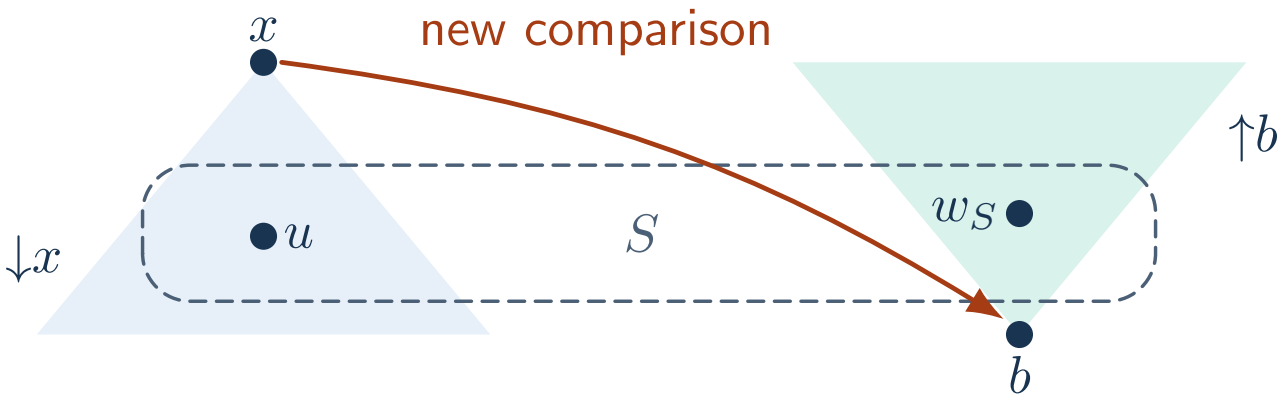
\begin{figure}[htbp]
\centering
\begin{tikzpicture}[proofpic]
\fill[ice] (2,1.7)--(.5,-.1)--(3.5,-.1)--cycle;
\fill[mint] (7,-.1)--(5.5,1.7)--(8.5,1.7)--cycle;
\draw[slate,densely dashed,rounded corners=9pt] (1.2,.12) rectangle (7.9,1.02);
\node[text=slate] at (4.5,.57) {$S$};
\node[dot] at (2,1.7) {};\node[above] at (2,1.76) {$x$};
\node[dot] at (7,-.1) {};\node[below] at (7,-.16) {$b$};
\node[dot] at (2,.55) {};\node[right] at (2.05,.55) {$u$};
\node[dot] at (7,.7) {};\node[left] at (6.95,.7) {$w_S$};
\draw[arr,rust] (2.12,1.7) to[bend left=12] (6.9,0);
\node[text=rust] at (4.2,1.9) {new comparison};
\node[anchor=east] at (.75,.4) {${\downarrow}x$};
\node[anchor=west] at (8.3,1.2) {${\uparrow}b$};
\end{tikzpicture}
\caption{The split of $S$ that would result from the loss of the last incomparable witness at $a$.}\label{fig:split}
\end{figure}

If an incomparable requirement loses its last witness in $S$, the class must split between the two cones in \cref{fig:split}. Condition~\eqref{eq:guard} at $w_S$ rules out this split.

\begin{proof}
We consider the upper step. The set $G$ is finite, since there are finitely many classes. By Lemma~\ref{lem:cover}(c), some $b\in A$ lies outside all cones ${\downarrow}z$ with $z\in G$ and $\neg R(x,z)$. This is \eqref{eq:guard}. Fix any such $b$.

\emph{The new order.}
Since $x\in G$ and $R(x,x)$ is impossible, we have $b\not\le x$. Hence ${\downarrow}x$ and ${\uparrow}b$ are disjoint, and $<'$ is irreflexive. It is also transitive. A new comparison composed with an old one is again a pair in ${\downarrow}x\times{\uparrow}b$, and two new comparisons cannot be composed, since their common point would lie in both cones. By $P(x,b)$ and transitivity of $P$ we have ${<'}\subseteq P$. Its cones are
\[
 {\downarrow'}z=\begin{cases}{\downarrow}z\cup{\downarrow}x& b\le z,\\ {\downarrow}z&\text{otherwise},\end{cases}
 \qquad
 {\uparrow'}z=\begin{cases}{\uparrow}z\cup{\uparrow}b& z\le x,\\ {\uparrow}z&\text{otherwise},\end{cases}
\]
so \eqref{eq:cones} holds for the new order. No comparison $u<'z$ with $z\in F$ is new. Indeed, if $u\le x$ and $b\le z$, then \eqref{eq:guard} gives $R(x,z)$, so $u\le x<z$ held before. Thus the order on $F$ is unchanged.

\emph{Incomparable witnesses.}
Let $S$ be the candidate class of an incomparable requirement at $a$. By assumption it has a witness $s\in S$ in the old order. Suppose that it has no witness in the new order. Then $S\subseteq{\downarrow'}a\cup{\uparrow'}a$, and in particular $s$ has become comparable with $a$. So $b\le a$ or $a\le x$, but not both. We show that in either case
\begin{equation}\label{eq:split}
 S\subseteq{\downarrow}x\cup{\uparrow}b,\qquad
 S\cap{\downarrow}x\ne\varnothing,\qquad S\cap{\uparrow}b\ne\varnothing.
\end{equation}
If $b\le a$, we add to the lower cone of $a$ the set $\downarrow x$, and the unchanged upper cone is contained in $\uparrow b$. If $a\le x$, we add $\uparrow b$ to the upper cone, and the unchanged lower cone is contained in $\downarrow x$.

In either case, the two old cones of $a$ together with the added cone cover $S$. Lemma~\ref{lem:cover}(a) lets us retain at most one cone of each kind. We must retain the added cone, since only it contains $s$. Hence the added cone and the unchanged cone cover $S$. We can now apply Lemma~\ref{lem:cover}(d) to the new order, since we have proved \eqref{eq:cones} and the order inclusions without assuming that witnesses survive. Thus some candidate lies outside the enlarged cone, so the unchanged cone also meets $S$. This proves \eqref{eq:split}.

Since $S$ meets $ {\uparrow}b$, it is not contained in the disjoint cone $ {\downarrow}x$. Thus $w_S$ was chosen and must lie in $ {\uparrow}b$. By \eqref{eq:guard}, $R(x,w_S)$ holds. Take $u\in S\cap{\downarrow}x$. Since $R$ is defined on classes, $R(x,u)$, so $x<u\le x$, a contradiction. Thus every incomparable requirement still has a witness.
\end{proof}

\begin{proof}[Proof of Lemma~\ref{lem:line}(b)]
Initially all incomparable requirements have witnesses and $F_0$ is empty. Processing an incomparable requirement preserves the order and adds at most two points to $F$. Every upper or lower step is possible by Lemma~\ref{lem:extension} and preserves the hypotheses needed for the next step. By induction the construction proceeds, preserving the order on the protected set at every step.

The orders increase, so any two comparisons in $<_\infty$ occur together at a finite stage. Thus $<_\infty$ is a strict partial order with $ <_0\subseteq{<_\infty}\subseteq P$. Every upper or lower witness persists once chosen. Each incomparable witness stays incomparable with the position it serves because both remain protected. This proves (S4). All colours occur, (L1) gives (S2), and $<_0$ already compares every pair of distinct conflicting positions, giving (S3).
\end{proof}

\paragraph{Example (the role of representatives).}
Consider $a_0\prec a_1\prec b$ with distinct labels, classes $A=\{a_0,a_1\}$ and $B=\{b\}$, each with its own colour and feature, also called $A$ and $B$. The only conflict is between $A$-points. Take $Z_<=R=\varnothing$ and
$P=\{(a_0,a_1),(a_0,b),(b,a_1)\}$.
Each $A$-point requires $(<,B)\lor(>,B)$ and $b$ requires $(\perp,A)$. The tests pass. Indeed, $\{b\}$ has no forced bounds, while the only forced upper and lower bounds of $A$ are $a_1$ and $a_0$, respectively, and $b$ is initially incomparable with both.

After introducing twins of $b$, first choose $a_0<b_0$, using $b_1$ as the representative of $B$. With $F$ still empty, omitting the representatives would allow $b_0<a_1$ next, leaving $b_0$ without an incomparable witness. The lower step protects $a_0$, the only member of $A$ outside $\uparrow a_1$. Since $a_0<b_0$ and $\neg R(a_0,a_1)$, this rules out $b_0$. We can use a fresh twin outside the guard set instead.

\subsection{Checking the line}\label{sec:check}
By Lemma~\ref{lem:line} it remains to enumerate the label systems with at most $B$ labels and test each for a line satisfying (C1)--(C3). Fix one such system with $d=|\Lambda|\ge1$. We express this test in temporal logic over the reals.

\paragraph{Temporal logic.}
We call real numbers \emph{times}. Each proposition may hold at an arbitrary set of times. The formula $\alpha\,\mathsf U\,\beta$ (until) holds at $t$ if $\beta$ holds at some $s>t$ and $\alpha$ holds throughout $(t,s)$. The formula $\alpha\,\mathsf S\,\beta$ (since) is its mirror image for the past. We write $\top$ for truth, so $\top\,\mathsf U\,\beta$ says that $\beta$ holds at some later time. We write $\mathsf G\alpha$ for $\alpha\land\neg(\top\,\mathsf U\,\neg\alpha)\land\neg(\top\,\mathsf S\,\neg\alpha)$, which says that $\alpha$ holds at all times. Satisfiability over the reals is in PSPACE~\cite{Reynolds10,Rabinovich12}.

\paragraph{Times and positions.}
We use every label as a proposition and require that at most one label holds at each time. The times at which a label holds are the \emph{positions} of the line, and a \emph{$j$-position} is a position labelled $j$. All other times are empty.
\paragraph{Escaping a conflict path.}
The witness tests ask whether some position of a given label lies outside $I(z)$ or $O(z)$. The difficulty is to express the absence of a conflict path without listing all possible sequences of labels.

For a label $i$ and any real time $t$, a conflict path from $(i,t)$ consists of positions $t<u_1<\cdots<u_r$, with $r\ge1$, such that the first label conflicts with $i$ and consecutive labels conflict. The first step counts even when $t$ carries no label. We say that a position $y>t$ \emph{escapes} if there is no such path to $y$.

A shortest path has at most $d$ steps. Indeed, if two steps start with the same label, the earlier start can take the later step directly. The starting label $i$ at time $t$ counts as one of these labels. For $0\le r\le d$ use a fresh proposition $X^r_{ij}$ at time $t$ to say that some $j$-position after $t$ cannot be reached from $(i,t)$ in at most $r$ steps.

\begin{figure}[htbp]
\centering
\begin{tikzpicture}[proofpic]
\foreach \y in {0,-1.05,-2.1}{
 \draw[arr] (-.3,\y)--(6.6,\y);
 \draw[fill=white] (0,\y) circle (2.6pt);
 \node[above=2pt] at (0,\y) {$i$};\node[below=2pt] at (0,\y) {$t$};}
\node[dot] at (2,0) {};\node[above=2pt] at (2,0) {$j$};
\foreach \x in {3.6,5.2}{\node[dot] at (\x,0) {};\node[above=2pt] at (\x,0) {$k$};}
\node[anchor=west,align=left] at (7,0) {no $k$-position between $t$ and the target};
\foreach \x/\l in {2/k,3.6/k,5.2/j}{\node[dot] at (\x,-1.05) {};\node[above=2pt] at (\x,-1.05) {$\l$};}
\node[below=2pt] at (2,-1.05) {$s$};
\node[anchor=west,align=left] at (7,-1.05) {no path of at most $r$ steps from $(k,s)$};
\foreach \x in {.53,.62,.75,1.2,2}{\node[dot,inner sep=1.3pt] at (\x,-2.1) {};}
\node[font=\scriptsize] at (.29,-2.1) {$\cdots$};
\node[above=2pt] at (.75,-2.1) {$k$};\node[above=2pt] at (1.2,-2.1) {$k$};\node[above=2pt] at (2,-2.1) {$k$};
\node[dot] at (5.2,-2.1) {};\node[above=2pt] at (5.2,-2.1) {$j$};
\node[anchor=west,align=left] at (7,-2.1) {no path of at most $r$ steps from $(k,t)$};
\end{tikzpicture}
\caption{The three cases for a possible first step to a $k$-position. In the last two cases the target cannot be reached in at most $r$ further steps from the indicated start. The hollow circle marks the start $(i,t)$. In the middle case the infimum $s>t$ may or may not carry $k$. In the last case the infimum is $t$ itself.}\label{fig:until}
\end{figure}
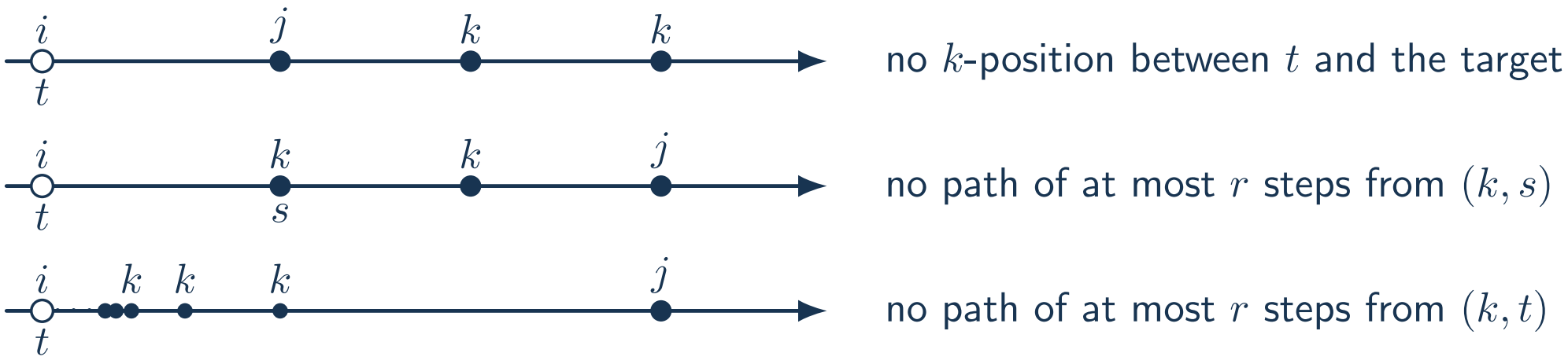

To rule out paths of length at most $r+1$ to a target $y$, first exclude a direct conflict. Then consider each possible first label $k$ separately. Either there is no $k$ in $(t,y)$, or we restart the test with $r$ steps at the infimum of these $k$-positions. This time may equal $t$, as shown in \cref{fig:until}.

At every time impose the following equivalences, for all $i,j$ and $0\le r<d$.
\begin{equation}\label{eq:until}
\begin{aligned}
 X^0_{ij}&\ \longleftrightarrow\ \top\,\mathsf U\,j,\\
 X^{r+1}_{ij}&\ \longleftrightarrow\ \neg K(i,j)\ \land\ (\top\,\mathsf U\,j)
\land\!
 \bigwedge_{k:\,K(i,k)}
 \bigl(X^r_{kj}\ \lor\ (\neg k\,\mathsf U\,(j\lor X^r_{kj}))\bigr).
\end{aligned}
\end{equation}
The separate disjunct $X^r_{kj}$ permits a restart at $t$ itself. For instance, take $t=0$, a $k$ at every $1/n$ for $n\ge1$, a single $j$ at $2$, and only the conflict between $i$ and $k$. The target escapes, yet no strictly later time can be reached without an intervening $k$.

\begin{lemma}\label{lem:until}
On any labelled subset of the reals, \eqref{eq:until} defines all $X^r_{ij}$ uniquely with their stated meanings.
\end{lemma}
\begin{proof}
The base case is immediate. Suppose the claim holds at layer $r$.

If a $j$-position $y>t$ cannot be reached in at most $r+1$ steps, then $\neg K(i,j)$. Fix $k$ conflicting with $i$. If $(t,y)$ contains no $k$-position, the until formula can stop at $y$. Otherwise let $s$ be the infimum of the $k$-positions in $(t,y)$. A path from $(k,s)$ to $y$ of at most $r$ steps would start by landing at a point $u>s$. Some $k$-position in $(t,y)$ lies before $u$ and could take that same step, giving a path of at most $r+1$ steps from $(i,t)$. Hence $X^r_{kj}$ holds at $s$. Use the first disjunct if $s=t$, and otherwise stop the until at $s$.

Conversely, suppose the right side holds. For each $k$ conflicting with $i$ we can choose a $j$-position $y_k>t$ unreachable in at most $r$ steps from any $k$-position in $(t,y_k)$. Indeed, if the until ends at a $j$-position, use that position. Otherwise we have $X^r_{kj}$ at some $s\ge t$ with no $k$ in $(t,s)$. Use its target $y_k>s$. Any intervening $k$-position is at or after $s$, so a path from it could take the same first step from $(k,s)$.

Take the earliest of these finitely many $y_k$, or any later $j$-position if there are no conflicting labels. A direct step to this $y$ is excluded. On any longer path of at most $r+1$ steps, the first step lands at some $k$-position in $(t,y)$. The remaining path has at most $r$ steps, and its last step can be redirected to $y_k\ge y$, a contradiction.
\end{proof}

Write $\mathsf X^+_{ij}=X^d_{ij}$ and $\chi^+_{ij}$ for the conjunction of the defining equivalences for $i,j$. Thus $\mathsf X^+_{ij}$ holds at $t$ exactly when some later $j$-position escapes from $(i,t)$. For the past take a separate copy of the propositions and replace $\mathsf U$ by $\mathsf S$, obtaining $\mathsf X^-_{ij}$ and $\chi^-_{ij}$. By symmetry of $K$, at an $i$-position $t$ the formula $\mathsf X^-_{ij}$ says that some earlier $j$-position has no conflict path to $t$.

\paragraph{Conditions (C1) and (C2).}
Relations between labels do not depend on time, so in formulas they stand for $\top$ or $\neg\top$. An empty disjunction is false. For (C1) we require $\neg\mathsf G\neg(\bigvee_{i:\,c(i)=c}i)$ for each colour $c$, which says that some label of this colour occurs. Condition (C2) forbids some labels and some pairs of labels. If $R(i,i)$ holds, then $i$ must not occur, and we require $\mathsf G\neg i$. An $i$-position must not precede a $j$-position if
\[
 R(j,i)\quad\text{or}\quad
 K(i,j)\land\neg P(i,j).
\]
For all such $i,j$, possibly equal, we require $\mathsf G(i\to\neg(\top\,\mathsf U\,j))$.

\paragraph{Positions outside $I(z)$ and $O(z)$.}
At an $i$-position $z$ we use three formulas to find a $j$-position outside $I(z)$, outside $O(z)$ or outside their union. Each formula is the disjunction of the three entries for a position before, at or after $z$. Under (C2) and the defining equivalences these tests are exact by Lemma~\ref{lem:until}.
\[
\renewcommand{\arraystretch}{1.3}
\begin{array}{l|l|c@{\quad}c@{\quad}c}
 & \text{outside} & \text{before }z & \text{at }z & \text{after }z\\ \hline
 \mathsf{Out}^I_{ij} & I(z) & \mathsf X^-_{ij}\land\neg R(j,i) & i=j\land\neg K(i,i) & \top\,\mathsf U\,j\\
 \mathsf{Out}^O_{ij} & O(z) & \top\,\mathsf S\,j & i=j\land\neg K(i,i) & \mathsf X^+_{ij}\land\neg R(i,j)\\
 \mathsf{Out}^{IO}_{ij} & I(z)\cup O(z) & \mathsf X^-_{ij}\land\neg R(j,i) & i=j\land\neg K(i,i) & \mathsf X^+_{ij}\land\neg R(i,j)
\end{array}
\]
Indeed, every position after $z$ lies outside $I(z)$ by (C2). An earlier one lies outside it if neither a required comparison nor a conflict path puts it below $z$. The case of $O(z)$ is dual. The last row tests both conditions on the same position.

\paragraph{Condition (C3).}
Now we translate the tests. A position $z$ is a forced upper bound of a set of candidates if and only if no candidate is outside $I(z)$. So the test for $(<,f)$ says that for every position $z$ with $\neg R(x,z)$ some candidate is outside $I(z)$. Let $i$ be the label of $x$ and let $L$ be a class of labels carrying $f$. The candidates are the positions whose label $j\in L$ satisfies $P(i,j)$. If $k$ is the label of $z$, the test becomes
\[
 \bigwedge_{k:\,\neg R(i,k)}\mathsf G\Bigl(k\to\bigvee_{j\in L,\,P(i,j)}\mathsf{Out}^I_{kj}\Bigr).
\]
For $(>,f)$ we use
\[
 \bigwedge_{k:\,\neg R(k,i)}\mathsf G\Bigl(k\to\bigvee_{j\in L,\,P(j,i)}\mathsf{Out}^O_{kj}\Bigr).
\]
The test for $(\perp,f)$ requires a candidate outside $I(x)\cup O(x)$ and excludes forced upper bounds $z$ with $P(z,x)$ and forced lower bounds $z$ with $P(x,z)$. Its formula is
\[
 \Bigl(\bigvee_{j\in L}\mathsf{Out}^{IO}_{ij}\Bigr)\ \land
 \bigwedge_{k:\,P(k,i)}\mathsf G\Bigl(k\to\bigvee_{j\in L}\mathsf{Out}^I_{kj}\Bigr)\ \land
 \bigwedge_{k:\,P(i,k)}\mathsf G\Bigl(k\to\bigvee_{j\in L}\mathsf{Out}^O_{kj}\Bigr).
\]
If any label in $L$ occurs, the positions with labels in $L$ form one class. Otherwise there are no candidates, and all three test formulas fail at $x$ for the reasons given after Definition~\ref{def:certificate}.

Let $\rho_i$ be the conjunction over the requirements of the colour of $i$. For each requirement take the disjunction of its test formulas over all alternatives $(s,f)$ in the requirement and all classes $L$ carrying $f$. An empty conjunction is true.

\paragraph{The complete formula.}
Let $\Phi_1$ and $\Phi_2$ be the conjunctions specified for (C1) and (C2). For the fixed label system we take
\[
 \Phi =
 \bigwedge_{i\ne j}\mathsf G\neg(i\land j)
 \ \land\ \bigwedge_{i,j}\mathsf G(\chi^+_{ij}\land\chi^-_{ij})
 \ \land\ \Phi_1\land\Phi_2
 \ \land\ \bigwedge_i\mathsf G(i\to\rho_i),
\]
where all indices range over $\Lambda$.

This concludes the construction. We now show its correctness and the space bound.

\begin{proof}[Proof of Proposition~\ref{prop:order}]
If $\Phi$ is satisfied, the positions satisfy (C1) and (C2). By Lemma~\ref{lem:until} and the table above, each test is equivalent to its translation, so (C3) holds as well. The positions may be uncountable. For each length from $1$ to $d$ we can quantify the intermediate positions of a conflict path in first-order logic. Since these lengths suffice, (C1)--(C3) are expressible by a first-order sentence over the labelled order. By the downward L\"owenheim--Skolem theorem the labelled order has a countable elementary suborder, hence a certificate.

Conversely, every countable linear order embeds into the rationals. Place the positions of a certificate at their images in the reals and leave all other times empty of labels. Interpret the auxiliary propositions by \eqref{eq:until} and its mirror image. The tests are exact, so $\Phi$ holds.

A partition uses $O(d\log(d+1))$ bits, and the colour assignments and relation tables take polynomial space in $B$ and the input length. There are $2(d+1)d^2$ auxiliary propositions. Their definitions use $O((d+1)^4)$ symbol occurrences, since we refer to the preceding layer by name. The remaining conjunctions and disjunctions have fixed nesting depth and polynomially many choices at each level. Hence $\Phi$ has polynomial length in $B$ and the bit length of $I$. We construct it for each label system in turn and apply the PSPACE procedure.
\end{proof}

\section{Undecidability with exact reflexive transitive closure}\label{sec:grid}

We reduce the domino problem on $\mathbb Z^2$~\cite{Berger66,JeandelV20}. We are given a finite tile set $\mathcal D$ and relations $H,V\subseteq\mathcal D^2$ for horizontal and vertical neighbours. We write $p=(p_H,p_V)$ for points of $\mathbb Z^2$ and $e_H=(1,0)$, $e_V=(0,1)$. A \emph{tiling} is a map $f\colon\mathbb Z^2\to\mathcal D$ with
\(
 (f(p),f(p+e_H))\in H\) and \((f(p),f(p+e_V))\in V\) for all $p$. The \emph{domino problem} asks whether a given tile set admits a tiling.

We first show how to isolate three consecutive positions on a given axis (\cref{sec:warm}). Applying this construction on two axes gives the reduction in \cref{sec:axes}. We then recover both axes in $\FO[E,E^*]$ (\cref{sec:transfer}).

\subsection{One given axis}\label{sec:warm}

We first work in $\FO[E,E^*,C,M]$, which allows arbitrary unary predicates and imposes the following restrictions on $C$ and $M$.
\begin{itemize}
\item The induced graph on $C$ is isomorphic to $(\mathbb Z,\{(i,i-1):i\in\mathbb Z\})$. We write $C=\{c_i:i\in\mathbb Z\}$, so that the edges within $C$ are exactly $c_i\to c_{i-1}$. We order the elements of $C$ by their indices.
\item Every element of $M$, called a \emph{main}, has exactly one $E$-successor in $C$. A \emph{main of} $c_i$ is a main whose successor in $C$ is $c_i$.
\end{itemize}
The sentence also uses \emph{shadows}, marked by a unary predicate. A main $x$ and a shadow $y$ \emph{see each other} if $\neg E^*(x,y)$.

Through $C$, a main of $c_i$ reaches $c_i$, every $c_j$ with $j<i$, and every shadow with an edge from one of these elements. Absence of a path through $C$ therefore describes only a half-line. A sentence can cut it down to three elements, using a second chain $C^-$ and phases modulo five. We require $C,C^-,M$ and the shadows to be pairwise disjoint. Let $\varphi$ consist of this condition and the following ones.
\begin{conditions}{(G)}
\item[(G)] No edge enters a main. Edges into $C$ come from mains or from $C$, edges into $C^-$ come from mains or from $C^-$, and edges into shadows come from $C$ or from $C^-$. Any two elements of $C^-$ are comparable by $E^*$. Every element of $C$ has an edge from a main, and every shadow has an edge from an element of $C$.
\item[(P)] Each main, each shadow and each element of $C$ has a phase $\rho$ in $\mathbb Z/5\mathbb Z$. All phase arithmetic is modulo five. An edge within $C$ decreases the phase by 1. An edge from a main to $C$ or from $C$ to a shadow preserves it.
\item[(U)] If a main of phase $r$ sees a shadow of phase $r'$, then $r'\in\{r+1,r+2,r+3\}$.
\item[(E)] A main of phase $r$ sees shadows of each of the phases $r+1$, $r+2$ and $r+3$.
\end{conditions}
The four sorts need not exhaust the domain. By (G), no edge from outside their union enters it. Thus a path from a main to a shadow consists of the main, a nonempty run of points of $C$ or a nonempty run of points of $C^-$, and the shadow. In particular, a main of $c_i$ reaches through $C$ exactly the elements $c_j$ with $j\le i$. A shadow \emph{belongs} to $c_j$ if $c_j$ is the least element of $C$ from which it is reachable. For a main $x$ we write $L(x)$ for the set of points of $C^-$ reachable from $x$.

\begin{lemma}\label{lem:warm}
(a) The sentence $\varphi$ has a model.
(b) Every model of $\varphi$ satisfies the following.
\begin{conditions}{(ii)}
\item[(i)] If $x$ is a main of $c_i$, $x'$ is a main of $c_k$ and $i<k$, then $L(x)\supsetneq L(x')$.
\item[(ii)] Every shadow seen by a main belongs to some $c_j$, has an edge from $c_j$ and has the same phase as $c_j$. A main of $c_i$ sees only shadows belonging to $c_{i+1}$, $c_{i+2}$ and $c_{i+3}$, and it sees at least one shadow belonging to each of them.
\end{conditions}
\end{lemma}

The shadows seen by a main belong to exactly three consecutive elements of $C$. For mains of consecutive elements these triples overlap in two elements. Several mains may share an element, and several shadows may belong to one element.

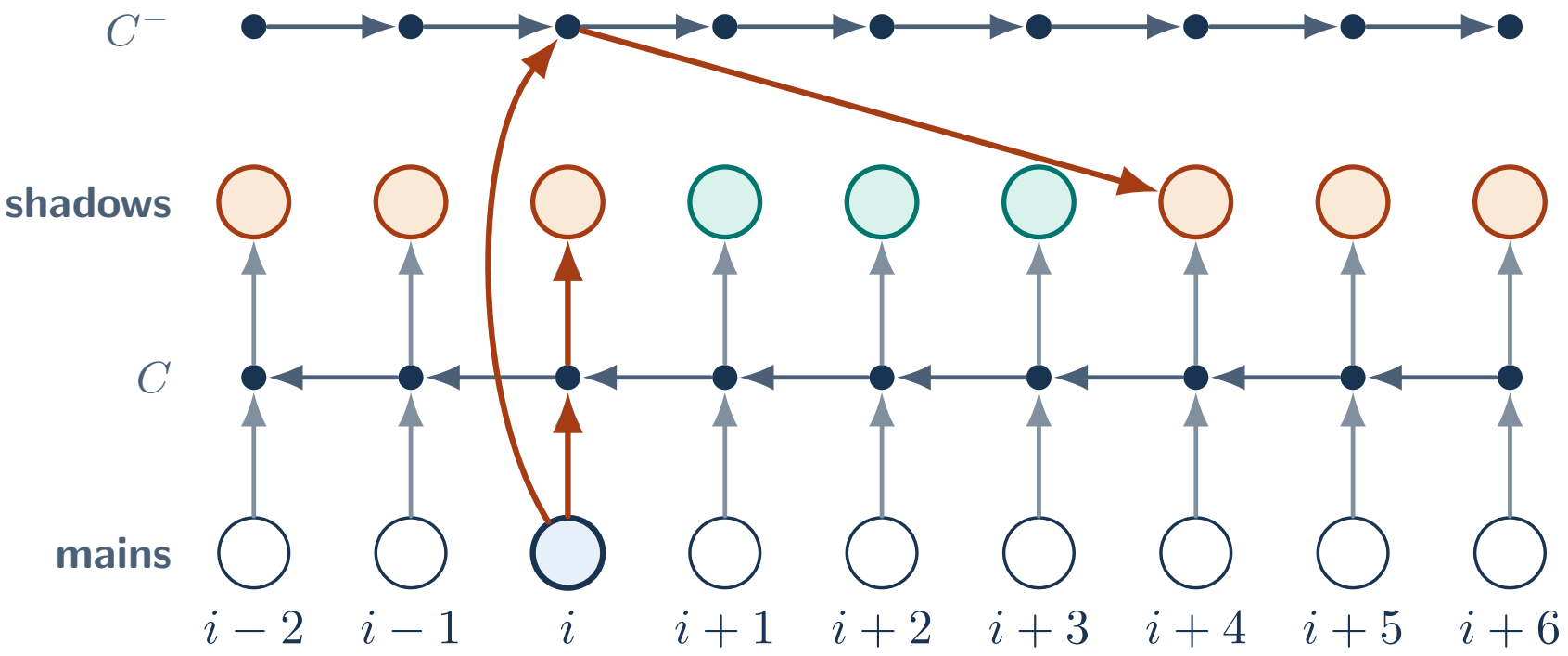
\begin{figure}[htbp]
\centering
\begin{tikzpicture}[proofpic,x=1.12cm,y=1cm]
\foreach \k in {-2,...,6}{
 \node[dot] (c\k) at (\k,1.25) {};
 \node[dot] (d\k) at (\k,3.75) {};
}
\foreach \k in {-1,...,6}{\pgfmathtruncatemacro{\j}{\k-1}\draw[arr,slate] (c\k)--(c\j);}
\foreach \k in {-2,...,5}{\pgfmathtruncatemacro{\j}{\k+1}\draw[arr,slate] (d\k)--(d\j);}
\foreach \k in {-2,...,6}{
 \node[circle,draw=ink,fill=white,minimum size=5mm] (m\k) at (\k,0) {};
 \draw[arr,slate!70] (m\k)--(c\k);
}
\foreach \k in {-2,...,0,4,5,6}{\node[circle,hot,minimum size=5mm] (s\k) at (\k,2.5) {};}
\foreach \k in {1,2,3}{\node[circle,cool,minimum size=5mm] (s\k) at (\k,2.5) {};}
\foreach \k in {-2,...,6}{\draw[arr,slate!70] (c\k)--(s\k);}
\node[circle,draw=ink,fill=ice,line width=1.2pt,minimum size=5mm] at (0,0) {};
\draw[arr,rust,line width=1.2pt] (m0)--(c0);
\draw[arr,rust,line width=1.2pt] (c0)--(s0);
\draw[arr,rust,line width=1.2pt] (m0) .. controls (-.62,1.1) and (-.62,2.9) .. (d0);
\draw[arr,rust,line width=1.2pt] (d0)--(s4);
\node[tag,anchor=east] at (-2.45,0) {mains};
\node[tag,anchor=east] at (-2.45,1.25) {$C$};
\node[tag,anchor=east] at (-2.45,2.5) {shadows};
\node[tag,anchor=east] at (-2.45,3.75) {$C^-$};
\foreach \k/\l in {-2/{i-2},-1/{i-1},0/i,1/{i+1},2/{i+2},3/{i+3},4/{i+4},5/{i+5},6/{i+6}}{\node[below=2pt] at (m\k.south) {$\l$};}
\end{tikzpicture}
\caption{The model in the proof of Lemma~\ref{lem:warm}(a). Column $k$ contains the main of $c_k$, the element $c_k$ and the shadow of $c_k$. Point $a_n$ of $C^-$ is drawn in column $-n$, so the new chain runs in the opposite direction. A main enters $C^-$ in its own column, and a point of $C^-$ has edges to the shadows at least four columns to its right. The main of $c_i$ reaches the shadows up to column $i$ through $C$ and those from column $i+4$ on through $C^-$. Only one of these paths is shown in each chain. The main sees exactly the three shadows in between.}\label{fig:warm}
\end{figure}

\begin{proof}
\emph{Part (a).}
Each $c_i$ gets one main $\underline c_i$ with the edge $\underline c_i\to c_i$ and one shadow $\overline c_i$ with the edge $c_i\to\overline c_i$. We give $c_i$, $\underline c_i$ and $\overline c_i$ the phase $i\bmod5$. The chain $C^-$ consists of points $a_n$ for $n\in\mathbb Z$ with edges $a_n\to a_{n'}$ for all $n'<n$. We put
\[
 \underline c_i\to a_n\iff n\le -i,\qquad
 a_n\to\overline c_j\iff n>-j+3.
\]
To reach $\overline c_j$ through $C^-$, the main $\underline c_i$ needs an integer $n$ with $-j+3<n\le -i$, which exists exactly when $j\ge i+4$. Through $C$ it reaches $\overline c_j$ exactly when $j\le i$. Hence $\underline c_i$ sees $\overline c_j$ if and only if $i<j\le i+3$ (\cref{fig:warm}), and all conditions hold.

\emph{Part (b).}
We fix a model of $\varphi$. The only edges within $C$ are $c_i\to c_{i-1}$, so by (P) the phase grows by one from $c_{i-1}$ to $c_i$. After adding a constant to all phases, $c_i$ and its mains have phase $i\bmod5$.

Let a shadow $y$ be seen by a main of $c_i$. The elements of $C$ from which $y$ is reachable form a nonempty set, since $y$ has an edge from $C$. This set is closed upwards and contains no $c_j$ with $j\le i$, so it has a least element $c_j$, and $j>i$. A path from $c_j$ to $y$ runs down $C$ and then takes an edge to $y$. By minimality it takes this edge at $c_j$, so $y$ has phase $j$ by (P).

For a shadow $y$ let $F(y)$ be the set of points of $C^-$ from which $y$ is not reachable. Both $L(x)$ and $F(y)$ are closed under moving forward along $C^-$. They are final segments of the total preorder $E^*$ on $C^-$, and any two of them are comparable by inclusion. A main $x$ of $c_i$ reaches a shadow $y$ belonging to $c_j$ through $C$ exactly when $j\le i$, and through $C^-$ exactly when some point of $L(x)$ reaches $y$. Thus $x$ sees $y$ if and only if $j>i$ and $L(x)\subseteq F(y)$.

\emph{Step 1. The new chain runs in the opposite direction.}
Let $x$ be a main of $c_i$ and $x'$ a main of $c_k$ with $i<k$. First let $i\not\equiv k$ modulo five, and suppose that $L(x)\subseteq L(x')$. By this criterion, every shadow seen by $x'$ is also seen by $x$, since the index of its element exceeds $k>i$. By (U) and (E), the phases of the shadows seen by a main of phase $r$ form exactly the set $\{r+1,r+2,r+3\}$. Hence $\{k+1,k+2,k+3\}\subseteq\{i+1,i+2,i+3\}$ modulo five, which forces $i\equiv k$. Since $L(x)$ and $L(x')$ are comparable by inclusion, $L(x)\supsetneq L(x')$. If $i\equiv k$, we apply this to $x$ and a main of $c_{i+1}$, and then to that main and $x'$. A main of $c_{i+1}$ exists by (G). This proves~(i).

\emph{Step 2. The window.}
Let $x$ be a main of $c_i$ seeing a shadow $y$. We have shown that $y$ belongs to some $c_j$ with $j>i$. If $j=i+4$, the phases of $x$ and $y$ differ by four, contrary to (U). Suppose $j>i+4$, and let $x'$ be a main of $c_{j-4}$, which exists by (G). By (i) we have $L(x')\subseteq L(x)\subseteq F(y)$, so $x'$ sees $y$. Their phases differ by four, again contrary to (U). Hence $j\in\{i+1,i+2,i+3\}$. By (E), $x$ sees shadows of the phases $i+1$, $i+2$ and $i+3$. By what we have just shown, they belong to $c_{i+1}$, $c_{i+2}$ and $c_{i+3}$. This proves~(ii).
\end{proof}

In the plane each axis will be a copy of this situation, with markers in the role of shadows.

\subsection{Undecidability with two given axes}\label{sec:axes}

The logic $\FO[E,E^*,C_H,C_V,M]$ has two restricted chains. For $d\in\{H,V\}$, the induced graph on $C_d$ is isomorphic to $(\mathbb Z,\{(i,i-1):i\in\mathbb Z\})$, and we write $C_d=\{c^d_i:i\in\mathbb Z\}$. Every element $x$ of $M$, again called a \emph{main}, has exactly one $E$-successor in $C_H$ and exactly one in $C_V$. If these are $c^H_{p_H}$ and $c^V_{p_V}$, we say that the main $x$ is \emph{at} $p=(p_H,p_V)$ and write $p_d(x)=p_d$. As before, formulas may use further unary predicates.

\begin{proposition}\label{prop:axes}
Satisfiability for $\FO[E,E^*,C_H,C_V,M]$ is undecidable.
\end{proposition}

We reduce the domino problem. A main at $p$ will carry the tile $f(p)$. A \emph{shadow} at $q$ checks the mains in the square $q+\{-1,0,1\}^2$ around $q$. For each axis it has a \emph{marker}, which plays the role of a shadow of \cref{sec:warm}.

\subparagraph*{The sentence.}
Our sentence $\Phi$ requires eight pairwise disjoint sorts. These are the mains $M$, shadows $Y$, chains $C_H,C_V,C_H^-,C_V^-$ and markers $U_H,U_V$. Each main or shadow $x$ carries a tile $\mathit{tile}(x)$ in $\mathcal D$ and phases $\rho_H,\rho_V$ modulo five, and we write $\rho=(\rho_H,\rho_V)$. Elements of $C_d$ and markers in $U_d$ carry $\rho_d$. A main $x$ and a shadow or marker $z$ \emph{see each other} if $\neg E^*(x,z)$. For each $d\in\{H,V\}$ we impose the conditions of \cref{sec:warm} on axis $d$.
\begin{conditions}{(G$_d$)}
\item[(G$_d$)] No edge enters a main. Edges into $C_d$ come from mains or from $C_d$, edges into $C_d^-$ come from mains or from $C_d^-$, and edges into $U_d$ come from $C_d$ or from $C_d^-$. Any two elements of $C_d^-$ are comparable by $E^*$. Every element of $C_d$ has an edge from a main, and every marker in $U_d$ has an edge from an element of $C_d$.
\item[(P$_d$)] An edge within $C_d$ decreases $\rho_d$ by one. An edge from a main to $C_d$ or from $C_d$ to $U_d$ preserves $\rho_d$.
\item[(U$_d$)] If a main sees a marker in $U_d$, then the marker's phase exceeds the main's phase $\rho_d$ by one, two or three.
\item[(E$_d$)] A main $x$ sees markers in $U_d$ of each of the phases $\rho_d(x)+1$, $\rho_d(x)+2$ and $\rho_d(x)+3$.
\end{conditions}
Shadows are tied to markers and to mains as follows.
\begin{itemize}
\item \emph{Projections.} Edges into shadows come from markers. Every shadow $y$ has, for each $d$, a \emph{projection} in $U_d$, a marker of phase $\rho_d(y)+2$ with an edge to $y$.
\item \emph{Partners.} A shadow $y$ and a main $x$ are \emph{partners at offset} $v$ if they see each other and $\rho(x)=\rho(y)+v$. We use the offsets in $\Delta=\{0,\,e_H,\,e_V,\,-e_H-e_V\}$. Every main and every shadow has a partner at each offset in $\Delta$. For \emph{every} pair of partners, the tiles are equal at offset $0$, satisfy $(\mathit{tile}(y),\mathit{tile}(x))\in H$ at offset $e_H$ and satisfy $(\mathit{tile}(y),\mathit{tile}(x))\in V$ at offset $e_V$.
\end{itemize}
All conditions are two-variable sentences without equality. Phase conditions such as $\rho(x)=\rho(y)+v$ are finite Boolean combinations of unary predicates. $\Phi$ is computable from $\mathcal D$, $H$ and $V$.

\subparagraph*{Intended model.}
Given a tiling $f$, we take a main $x_p$ for each $p\in\mathbb Z^2$. It carries tile $f(p)$ and phases $p\bmod5$, with edges to $c^H_{p_H}$ and $c^V_{p_V}$. We give $c_i^d$ phase $i\bmod 5$ on each axis $d$. For each $d$ and $i$ we take a marker $u^d_i$ of phase $i\bmod5$ with an edge $c^d_i\to u^d_i$. For each $q$ we take a shadow $y_q$ of tile $f(q)$ and phases $q\bmod5$, with edges $u^H_{q_H+2}\to y_q$ and $u^V_{q_V+2}\to y_q$. Each chain $C_d^-$ consists of points $a^d_n$ for $n\in\mathbb Z$ with edges $a^d_n\to a^d_{n'}$ for all $n'<n$, and we put
\[
 x_p\to a^d_n\iff n\le -p_d,\qquad a^d_n\to u^d_j\iff n>-j+3.
\]
As in the proof of Lemma~\ref{lem:warm}(a), the main $x_p$ sees $u^d_j$ exactly when $p_d<j\le p_d+3$. A main reaches a shadow only through one of its two markers. Hence $x_p$ sees $y_q$ exactly when $p_d<q_d+2\le p_d+3$ for both axes $d$, that is, $p\in q+\{-1,0,1\}^2$. Inside this square the phase difference determines the offset. Thus the partner of $y_q$ at offset $v$ is $x_{q+v}$, and the partner of $x_p$ at offset $v$ is $y_{p-v}$. The partners at $0$, $e_H$ and $e_V$ carry the tiles $f(q)$, $f(q+e_H)$ and $f(q+e_V)$, respectively, as required.

\subparagraph*{Applying Lemma~\ref{lem:warm} on each axis.}
In a model of $\Phi$, we use $C=C_d$, $C^-=C_d^-$, shadows from $U_d$, and phase $\rho_d$. By (G$_d$), no edge from outside $M\cup C_d\cup C_d^-\cup U_d$ enters this union. In particular, paths through the other axis or through $Y$ cannot change which markers in $U_d$ a main sees. These interpretations satisfy the restrictions of $\FO[E,E^*,C,M]$ and the sentence $\varphi$ of \cref{sec:warm}, so Lemma~\ref{lem:warm}(b) applies. All conditions are invariant under adding a constant to every phase $\rho_d$. We may therefore assume that $c^d_i$ has phase $\rho_d=i\bmod5$, so that a main at $p$ has phases $p\bmod5$. We write $L_d(x)$ for the set of points of $C_d^-$ reachable from a main $x$. A marker \emph{belongs} to an element of $C_d$ as in \cref{sec:warm}. By Lemma~\ref{lem:warm}(b)(ii), a marker seen by a main and belonging to $c_j^d$ has phase $j\bmod 5$. By the lemma, the following hold.
\begin{itemize}
\item If $x$ and $x'$ are mains with $p_d(x)<p_d(x')$, then $L_d(x)\supsetneq L_d(x')$.
\item A main at $p$ sees only markers in $U_d$ belonging to $c^d_{p_d+1}$, $c^d_{p_d+2}$ and $c^d_{p_d+3}$.
\end{itemize}
Moreover, through $C_d$ a main at $p$ reaches exactly the elements $c^d_j$ with $j\le p_d$.

\subparagraph*{The square of a shadow.}
Let $y$ be a shadow. It has a partner, so some main sees $y$. This main sees every marker with an edge to $y$, since a path to the marker would continue to $y$. In particular it sees the projections of $y$, which therefore belong to elements of $C_H$ and $C_V$. Let $u_H$ and $u_V$ be projections of $y$, belonging to $c^H_{q_H+2}$ and $c^V_{q_V+2}$. Every main seen by $y$ also sees $u_H$ and $u_V$, so it lies in the square $q+\{-1,0,1\}^2$ with $q=(q_H,q_V)$. Two projections in $U_d$ have the phase $\rho_d(y)+2$, so their elements are equal or at least five apart. In the latter case the corresponding squares would be disjoint, although $y$ sees a main. Hence $q$ does not depend on the choice of projections, and we say that $y$ is \emph{at} $q$. Its phases are $q\bmod5$, and the differences $-1,0,1$ are distinct modulo five. Therefore a partner of $y$ at offset $v\in\Delta$ lies at $q+v$.

\subparagraph*{Every position has a main.}
Let $x$ be a main at $p$ and $y$ its partner at offset $0$. The zero offset places $y$ at $p$. Its partners at $e_H$, $e_V$ and $-e_H-e_V$ lie at $p+e_H$, $p+e_V$ and $p-e_H-e_V$. Since $(-e_H-e_V)+e_H=-e_V$ and $(-e_H-e_V)+e_V=-e_H$, these steps generate $\mathbb Z^2$. Mains exist by (G$_H$), so every position has a main.

\subparagraph*{All mains at a position carry the same tile.}
We fix $p$, a main $x$ at $p$ and one of its partners $y$ at offset $0$, which is at $p$. On each axis $d$, the partners of $y$ at offsets $-e_H-e_V$ and $e_d$ are mains $x_D$ at $p-e_H-e_V$ and $x_d$ at $p+e_d$, which flank $p$ on this axis. Let $x''$ be any main at $p$, and suppose that $x''$ reaches $y$. The path passes through a marker in some $U_d$ with an edge to $y$, so its first step goes into $C_d$ or into $C_d^-$. In the first case it goes to $c^d_{p_d}$, which $x_d$ also reaches. In the second case it goes to a point of $L_d(x'')\subseteq L_d(x_D)$. Either way, $x_d$ or $x_D$ can follow the rest of the path and reach $y$, although both are partners of $y$. Hence $y$ sees $x''$. Since $\rho(x'')=\rho(x)=\rho(y)$, the two are partners at offset $0$, and $\mathit{tile}(x'')=\mathit{tile}(y)$.

Thus all mains at $p$ carry the same tile, which we call $f(p)$. The partners of $y$ at $e_H$ and $e_V$ give $(f(p),f(p+e_H))\in H$ and $(f(p),f(p+e_V))\in V$. Hence $f$ is a tiling, which proves Proposition~\ref{prop:axes}.

\subsection{Removing the given axes}\label{sec:transfer}

We now prove \cref{thm:reach}. In $\FO[E,E^*]$ the chains may be dense or contain cycles, and a main may have several successors on a chain. We recover discrete coordinates by grouping mains of the same phase into blocks. Each marker singles out three consecutive blocks and determines which one lies in the middle.

In \cref{sec:axes}, a main at coordinate $i$ sees markers at $i+1,i+2,i+3$, so the projection of a shadow at coordinate $j$ is at $j+2$. We now centre the three visible coordinates at $i$. The projection then has coordinate $j$ and carries the same phase as the shadow. We also impose the visibility condition in both directions so that the markers determine the neighbours of each block.

\paragraph{The sentence.}
Given a domino instance $(\mathcal D,H,V)$, we partition the domain by unary predicates into mains $M$, shadows $Y$ and, for each $d\in\{H,V\}$, markers $U_d$ and chains $C_d^+,C_d^-$. We require a main to exist. Each main and shadow carries one tile and two phases $\rho_H,\rho_V$ modulo five. Each marker in $U_d$ carries just $\rho_d$. As in \cref{sec:axes}, a main $x$ and a marker or shadow $z$ see each other if $\neg E^*(x,z)$.

For each chain $C=C_d^\pm$ we allow edges from $M$ to $C$, within $C$, from $C$ to $U_d$ or $Y$, and from $U_d$ to $Y$. We forbid all other edges and require any two points of $C$ to be comparable by $E^*$.

We impose the following conditions on visibility.
\begin{itemize}
\item On axis $d$, a main of phase $r$ sees exactly the marker phases in $W_r=\{r-1,r,r+1\}$, and a marker of phase $r$ sees exactly the main phases in $W_r$. In each direction we require a witness of each listed phase and exclude all other phases.
\item Each shadow $y$ has a projection on each axis $d$, that is, a marker in $U_d$ of phase $\rho_d(y)$ with an edge to $y$.
\item As in \cref{sec:axes}, a shadow $y$ and a main $x$ are partners at offset $v$ if they see each other and $\rho(x)=\rho(y)+v$. Each main and each shadow has a partner at every offset in $\Delta=\{0,e_H,e_V,-e_H-e_V\}$. For every such pair we require equal tiles at offset zero and $(\mathit{tile}(y),\mathit{tile}(x))$ in $H$ at $e_H$ and in $V$ at $e_V$.
\end{itemize}
All tests of phases and tiles are finite Boolean combinations of unary predicates. Each witness condition relates just two points, so the sentence uses only two variables and no equality. Its size is polynomial in the domino instance.

\paragraph{From a tiling to a model.}
Given a tiling $f$, we take a main $x_p$ and a shadow $y_p$ of tile $f(p)$ and phases $p\bmod 5$ for each $p\in\mathbb Z^2$. On each axis we take markers $u_j^d$ of phase $j\bmod 5$ for $j\in\mathbb Z$, with edges $u_{p_d}^d\to y_p$. Each chain is a separate copy of the integers with edges from larger to smaller integers. On $C_d^\epsilon$, where $\epsilon=\pm1$, we add precisely the following edges involving a chain point $n$ and a point outside the chain:
\[
 x_p\to n\iff n\le\epsilon p_d,\qquad
 n\to u_j^d\iff n>\epsilon j+1,\qquad
 n\to y_q\iff n>\epsilon q_d+1.
\]
The last threshold is the one for the projection of $y_q$, so the edges from chains to shadows create no new reachable pairs. They only shorten walks, which we use in \cref{sec:unary}. Moving down a chain cannot enable a new exit. Hence a path from $x_p$ to $u_j^d$ through this chain exists exactly when $\epsilon p_d>\epsilon j+1$. Thus $x_p$ sees $u_j^d$ exactly when $|p_d-j|\le1$, giving both visibility conditions. Likewise $x_p$ sees $y_q$ exactly when $p\in q+\{-1,0,1\}^2$. In this square the phases determine the offset uniquely. Hence the partners at $v$ are precisely the pairs $y_q,x_{q+v}$, and the tiling supplies the required tile pairs.

\paragraph{From a model to blocks.}
We fix an axis $d$ and write $L^\pm(x)$ for the points of $C_d^\pm$ reachable from a main $x$. On each chain these sets are final segments of the total preorder $E^*$, hence nested. We order the mains by increasing $L^+(x)$, breaking ties arbitrarily. A \emph{block} is a maximal set of mains of one $d$-phase containing every main between any two of its members. We will recover coordinates for blocks, since a coordinate need not identify a unique main.

For mains of different phases the inclusions on the two chains must be strict and opposite. Indeed, if both reachable sets of $x$ were contained in the corresponding sets of $x'$, every path from $x$ to a marker in $U_d$ could be followed from $x'$ after its first step. Every marker seen by $x'$ would then be seen by $x$. This is impossible since different phases give distinct sets of three visible phases. Thus mains tied on $L^+$ have the same phase, so breaking ties cannot change the blocks. Between two distinct blocks of the same phase there is a main of another phase. Applying the argument twice shows that across any two blocks $L^+$ strictly grows and $L^-$ strictly shrinks.

Consequently, if a marker sees mains in two blocks, it sees every main in each intervening block. A path from an intervening main through $C_d^+$ could also be followed from the later main, and one through $C_d^-$ from the earlier main.

We say that a marker sees a block if it sees at least one of its mains.

\begin{lemma}\label{lem:three}
A marker of phase $r$ sees exactly three blocks. They are consecutive, and the middle one has phase $r$. Every block of phase $s$ has neighbours of phases $s-1$ and $s+1$.
\end{lemma}

\begin{figure}[htbp]
\centering
\begin{tikzpicture}[proofpic]
\foreach \i/\n in {0/r-2,1/r-1,2/r,3/r+1,4/r+2}{
\node[card,minimum width=1.6cm] at (2*\i,0) {$\n$};}
\foreach \i/\n/\c in {0/r-1/sea,1/r/ink,2/r+1/rust}{
\draw[\c,line width=1pt] (2*\i-.65,-.6-.45*\i)--++(0,-.17)--++(5.3,0)--++(0,.17);
\node[anchor=west,text=\c] at (9,-.77-.45*\i) {phase $\n$};}
\end{tikzpicture}
\caption{Triples seen by three markers visible from a main of phase $r$. The outer two triples intersect only in its block. The order may be reversed.}\label{fig:triples}
\end{figure}
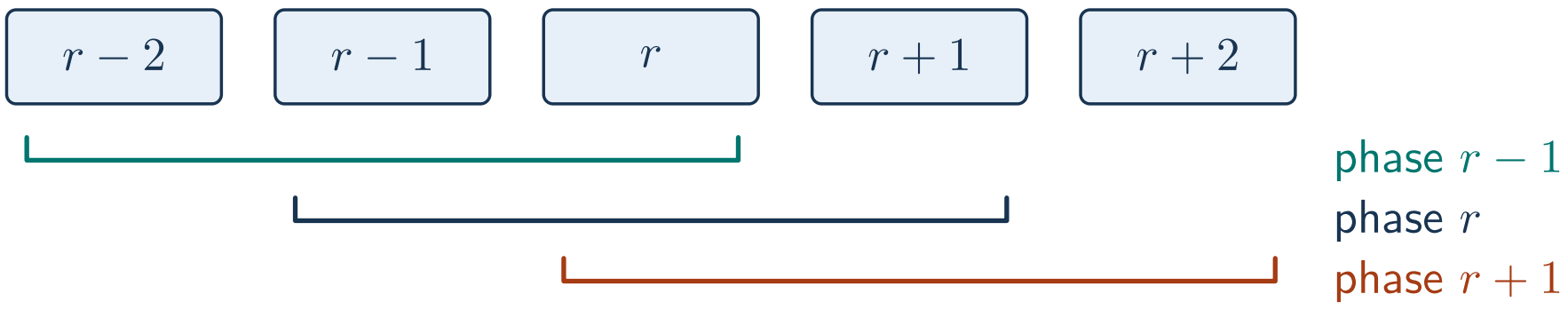

\begin{proof}
Suppose a marker of phase $r$ sees two different blocks of phase $s$. Between them it sees a main of phase $t\ne s$. This main sees a marker of some phase $k\in W_t\setminus W_s$. Since $k\notin W_s$ implies $s\notin W_k$, the new marker sees no main of phase $s$, so by the preceding observation it can see mains only strictly between the two blocks. All of them are seen by the original marker. Thus $W_k\subseteq W_r\setminus\{s\}$. This is impossible, since the left side has three elements and the right side two. Each marker therefore sees exactly three blocks, and they are consecutive.

Now a marker of phase $r$ sees a main of phase $r$ in some block $B$. This main also sees markers of phases $r-1$ and $r+1$. The three markers give three different triples of consecutive blocks containing $B$, since their phase sets differ. As illustrated in \cref{fig:triples}, there are at most three such triples, according as $B$ comes first, second or last. Since $W_{r-1}\cap W_{r+1}=\{r\}$, the triples for $r-1$ and $r+1$ share only $B$. They must be the two with $B$ at an end. Hence the original marker has $B$ in the middle. Every main sees a marker of its own phase, so every block has neighbours of the two adjacent phases.
\end{proof}

\paragraph{Coordinates and tiles.}
We fix one main. On each axis we number its block by an integer congruent to its phase. We proceed in both directions, increasing the index towards the neighbour of phase one higher. At each step the other neighbour continues the numbering, since the two neighbours have distinct phases. In particular, if we enter a block of phase $r$ from one of phase $r-1$, we leave it towards phase $r+1$. Thus increasing indices consistently follow the block order or its reverse on each axis. No block can be revisited, since we always leave a block on the side opposite to the one from which we entered. This gives a copy of $\mathbb Z$ on each axis. Other blocks may lie outside these copies. We use only mains whose two blocks have been numbered. Their indices give their position $p$.

For a main at $p$ we choose a shadow $y$ partnering it at zero. Choose one projection of $y$ on each axis. Every main seeing $y$ sees both chosen projections, since a path to either would continue to $y$. On each axis the projection has the phase of the chosen main, so its triple is centred at the block numbered $p_d$. Thus all mains seeing $y$ have numbered blocks and lie in $p+\{-1,0,1\}^2$. Their phases place each partner at offset $v$ exactly at $p+v$. Hence if some main is at $p$, then there are mains at $p+e_H$, $p+e_V$ and $p-e_H-e_V$. Since $(-e_H-e_V)+e_H=-e_V$ and $(-e_H-e_V)+e_V=-e_H$, these steps lead from our fixed main to every position.

Finally, suppose another main at $p$ reaches $y$. Its first step enters a chain on some axis $d$. The partners of $y$ at $e_d$ and $-e_H-e_V$ lie on opposite sides of the block numbered $p_d$ on that axis. One of them therefore reaches the same chain point, by the opposite inclusions of $L^+$ and $L^-$. It too would reach $y$, a contradiction. Thus every main at $p$ partners $y$ at zero and carries its tile. Calling this common tile $f(p)$, the partners at $e_H$ and $e_V$ give $(f(p),f(p+e_H))\in H$ and $(f(p),f(p+e_V))\in V$. This proves \cref{thm:reach}.\qed

\subsection{Eliminating unary predicates}\label{sec:unary}
The graph constructed from a tiling in \cref{sec:transfer} is acyclic, and every reachable pair is connected by a walk of length at most two. Indeed, a chain point has an edge to every other point it reaches, since moving down a chain cannot enable a new exit and the thresholds for $y_q$ and its projection on the same axis agree. A main has an edge to every chain point it reaches, and it reaches markers and shadows only through chain points. The graph still admits arbitrarily long walks, and we use this to eliminate the unary predicates. We encode each predicate by an edge to a vertex from which the longest walk has a given length.

\begin{corollary}
Satisfiability remains undecidable for equality-free two-variable sentences over $\{E,E^*\}$ on acyclic graphs satisfying $E^*=\Id\cup E\cup E^2$, where $\Id$ is the identity relation and $E^2$ relates the ends of walks of length two.
\end{corollary}

\begin{proof}
Let $P_0,\ldots,P_{t-1}$ be the unary predicates of the sentence in \cref{sec:transfer}. To the model constructed there from a tiling we add points $v_0,\ldots,v_t$ with edges $v_j\to v_i$ for $j>i$. Every old point has an edge to $v_t$. For $i<t$, we add $x\to v_i$ from an old point $x$ exactly when $P_i(x)$ holds. This preserves acyclicity and the two-step bound.

Indeed, no new point can reach an old one. Every old point reaches every new point in at most two steps through $v_t$, and every reachable pair of distinct new points is joined by an edge.

Let $A_0(x)=\top$ and $A_{i+1}(x)=\exists y\,(E(x,y)\land A_i(y))$, exchanging variable names in the recursive call. Thus $A_i$ tests for a walk of length $i$. Use $D=A_{t+1}$ and $F_i=A_i\land\neg A_{i+1}$. Require $\exists x\,D(x)$, restrict the original quantifiers to $D$, and replace each $P_i(x)$ by
$\exists y\,(E(x,y)\land F_i(y))$, with names exchanged for $P_i(y)$. The new quantifiers inside the tests are unrestricted. All formulas use only two variables and expand to polynomial size.

In the constructed graph $D$ picks out exactly the old vertices, since each has a walk through $v_t,v_{t-1},\ldots,v_0$, whereas $v_j$ has longest walk of length $j$. For $i<t$, only $v_i$ satisfies $F_i$, so the replacement reads exactly the intended bit. Reachability between old vertices is unchanged. Conversely, in any model of the translated sentence, every predecessor of a $D$-point satisfies $D$ by concatenation of walks. Every walk between retained points is therefore entirely retained. The restricted $E^*$ is the exact reflexive transitive closure of the restricted $E$. Interpreting each unary predicate on $D$ by its replacement in the full model now gives a model of the original sentence by induction on formulas. Thus the translated sentence has a model of the required form if and only if the domino instance has a tiling.
\end{proof}

\section{Conclusions}
The two constructions use transitivity in different ways. For $\FO[\mathrm{Trans}]$, a bounded set of labels suffices to describe the comparisons needed to reconstruct a model. The reconstruction uses infinitely many copies to preserve incomparable witnesses, so it does not yield a procedure for finite satisfiability. For $\FO[E,E^*]$, the absence of paths suffices to recover both axes of a grid. Even a bound of two on the distance between reachable vertices leaves this encoding intact.

\paragraph{Statement on the use of AI.}
The main results of this paper and their proofs originated with AI systems. The author spent many days understanding, verifying and editing them, and takes full responsibility for the final text and for any remaining errors.
 
\end{document}